\documentclass[aps,pra,superscriptaddress,longbibliography,nofootinbib]{revtex4-2}
\usepackage{amsmath,amsfonts,amsthm} 
\usepackage{graphicx}
\usepackage{comment}
 \usepackage{booktabs}
 \usepackage{appendix}
\usepackage{xcolor}
\usepackage{physics}
\usepackage{hyperref}
\usepackage{bm}
\usepackage{chngcntr}
\usepackage[utf8]{inputenc}
\usepackage{placeins}

\usepackage{mathtools}
\usepackage{braket} 

\usepackage{physics} 

\usepackage{txfonts}

\usepackage[T1]{fontenc}

\usepackage{hyperref} 
\hypersetup{
    colorlinks = true,
    linkcolor = magenta,
    citecolor = cyan,
    urlcolor = cyan 
}

\begin{document}

\baselineskip15pt

\title{Numerical methods for the estimation of  the critical temperature and chemical potential across the BCS-BEC crossover with Gaussian fluctuations}

\author{Juan C. Obeso-Jureidini}
\email{juan-e22@ciencias.unam.mx}
\author{Santiago F. Caballero-Ben{\'\i}tez}
\email{scaballero@fisica.unam.mx}
\affiliation{Departamento de F{\'\i}sica Cu{\'a}ntica y Fot{\'o}nica, LSCSC-LANMAC, Instituto de F{\'\i}sica, Universidad Nacional Aut{\'o}noma de M{\'e}xico, Ciudad de M{\'e}xico 04510, Mexico}

\begin{abstract}

The numerical calculation of quantum many-body properties involves subtleties that are rarely discussed in the literature. Here, we present numerical methods for calculating the thermodynamic quantities of the BCS-BEC crossover at the critical temperature, including Gaussian fluctuations beyond the mean-field approximation. We discuss numerical techniques for solving self-consistently the gap and number equations that determine the chemical potential and critical temperature as a function of the scattering length. We compare Matsubara-frequency sums with frequency integrals obtained by analytic continuation of the vertex function into the complex-frequency plane, highlighting the advantages and challenges of each approach. Mainly, the use of discrete Matsubara sums reduces the number of operations. The numerical methods shown here can be adapted to other quantum many-body systems.\\

\textbf{Keywords:} Critical phenomena, ultracold fermions, superconductivity, Gaussian fluctuations, numerical analysis.
\end{abstract}

\maketitle


\section{Introduction}

The observables of a quantum system can be calculated with the complete spectrum of eigenvalues and eigenstates of the Hamiltonian, regardless of the number of particles that compose the system, as presented in Introductory Quantum Mechanics. However, once we consider interactions between particles, the calculation of observables becomes a difficult task that requires a careful analysis of equations \cite{book_abrikosov,Fetter_quantum}. This has led to the development of quantum many-body techniques, which rely on a diverse set of simplifications for describing physical properties of quantum systems \cite{book_abrikosov,Fetter_quantum,Mahan1990many}. With the use of quantum field theory, we can calculate thermodynamic quantities such as free energies, chemical potentials, susceptibilities, and critical temperatures of a phase transition. By identifying the evolution in imaginary time, we can find estimates of the partition function of an interacting system by writing it as a functional integral. An extensive literature is devoted to introducing the basic concepts of such techniques from different perspectives (it would be hard to give an extensive list), ranging from Ultracold quantum gases \cite{Stoof2009ultracold}, condensed matter \cite{book_abrikosov,Fetter_quantum,Mahan1990many,book_Bruus,Altland_Simons_2023} to High Energy Physics \cite{Peskin_introduction,Duncan_conceptual,Weinberg_qft}. These techniques are important for comparing theory with experiments. Even in ultracold gases, temperature effects have to be taken into account \cite{Perali-TF-trapped,Kaschewski-corr-exp,Lianyi_Q_fluct_2D,Yao_measuring_pair}. State-of-the-art experiments involve optical lattices \cite{Su_fast_imaging_opt_lat,B1,doi:10.1126/science.ade4245,doi:10.1073/pnas.2600303123}, temperature gradients \cite{Zhenjie_thermography}, trapped gases \cite{Yao_measuring_pair,hernandez_mex_experiment,Li2024,Daix_spatial_charge}, homogenous gases \cite{Rajkov2026} , optical cavities \cite{JP1,JP2,JP3,Natale_Synch_cav}, and low dimensional systems \cite{TT1,TT2}. However, the numerical calculation of many-body properties requires a careful evaluation of equations, based on the approximations used for obtaining the equations. Numerical difficulties include divergences that arise in Matsubara sums when convergence factors are omitted \cite{Salasnich_tutor_path_int,Perali-TF-trapped,Ohashi-bcsbec-resonance}, convergence problems when calculating numerically complex integrals with poles infinitesimally displaced, and truncation problems when evaluating improper integrals, which require a careful handling of trimming error \cite{book_press2007numerical}. Also, the summation of Matsubara frequencies requires a careful analysis of its convergence. It is our particular objective to discuss the numerical subtleties that arise in these calculations. While the field is very big, we will focus on the particular case of the BCS-BEC crossover \cite{strinatibcs,Lanaro_finite-size,Bloch_rev,ohashibcs,Zwerger2011bcs,Levinsen-Parish,RevModPhys.96.025002}, whose critical properties require a refinement given by Quantum-Many body physics beyond the mean-field approach.\\

The BCS-BEC crossover is a continuum of quantum states that arises due to the modulation of particle-particle interaction strength between fermions of opposite spin. It is a smooth connection between the Bardeen–Cooper–Schrieffer (BCS) superfluid state of weakly interacting pairs \cite{BCS_theory} and the Bose-Einstein condensate (BEC) state of bosonic molecules formed by two strongly interacting fermions of opposite spin. It was theoretically proposed by Leggett in an effort to describe superfluidity in Helium-3 \cite{diat_Leggett}, and also envisioned by Eagles for describing superconductivity \cite{Eagles}. This model was experimentally realized in the group of Deborah Jin, with an ultracold gas of fermionic atoms \cite{fermi_gas_d_jin,regal_observation}. In these experiments, the use of Feshbach resonances allows the modulation of the interaction strength between fermionic atoms in different hyperfine states \cite{ketterlemaking,Chin_Feshbach}. One of the main objectives of analyzing different many-body models and refining the approximations is to find mechanisms responsible for the onset of superconductivity. In the mean-field description of the BCS-BEC crossover it is notorious that the large critical temperature predicted in the strongly interacting BEC side is spurious. Even for a non-interacting BEC, the phase transition happens at very low temperatures. The generalization of the BCS-BEC crossover to finite temperature was analyzed by Nozières and Schmitt-Rink who considered a separable potential to calculate the critical temperature of the normal-superfluid phase transition \cite{nsr}. Within the formalism of path integrals, Sá de Melo, Randeria, and Engelbrecht used Gaussian fluctuations on top of the mean-field values to calculate the critical temperature considering a contact interaction \cite{sa_de_melo-cross-glt}. Recent theoretical models have  extensively used the T-matrix approximation, which poses several difficulties when summing Feynman diagrams \cite{strinatibcs,ohashibcs,Chen2016,Takeda_instability_superfluid}. Another notable approach is using Quantum-Monte-Carlo simulations, which require careful sampling and computing resources \cite{Astrakharchik_QMC,Gandolfi_qmc,Richie-Halford_QMC,Wlazlowski_u_qmc}.\\

In the following we will give a brief introduction of the concepts of Gaussian fluctuations in the BCS-BEC crossover and then we will present the numerical analysis for solving self-consistently the equations that determine the thermodynamics of the system. In Section \ref{sec_Hamiltonian} we present the system and the Hamiltonian with the regularization scheme required for a contact interaction. Sections \ref{sec_grand_ensemble} and \ref{sec_gaussian_fluc} present the partition function within the path integral formalism and show the Gaussian approximation, respectively. After setting the equations we present our numerical analysis of the equations in Section \ref{sec_numerical_evaluation}. The concluding remarks are presented in Section \ref{sec_conclusion}.

\section{Hamiltonian}\label{sec_Hamiltonian}

Let us consider a diluted Fermi gas of two components $\sigma = \uparrow, \downarrow$ of mass $m$ and with equal populations $N_{\uparrow} = N_{\downarrow}$ in homogeneous space. We consider an interaction between pairs of different component approximated by an attractive contact interaction with coupling $g<0$. The Hamiltonian in terms of field operators is \cite{strinatibcs,ohashibcs,book_Bruus,Stoof2009ultracold,book_Negele}
\begin{equation}
\hat{H} = \int_{V} d^3 \vec{x} \Bigg\{ \sum_{\sigma} \hat{\psi}_{\sigma}^{\dagger}(x) \Bigg[  - \frac{\hbar^2}{2m} \nabla^2 \Bigg]\hat{\psi}_{\sigma}(x) + g \hat{\psi}_{\uparrow}^{\dagger}(x) \hat{\psi}_{\downarrow}^{\dagger}(x) \hat{\psi}_{\downarrow}(x) \hat{\psi}_{\uparrow}(x) \Bigg\}
\end{equation}
where we have introduced the field operators of free fermions $\hat{\psi}_{\sigma}(x)$ with spin component $\sigma $. Also, we have introduced the notation $x = (\vec{x},t)$ to evaluate the field at position $\vec{x}$ and time $t$. The auxiliary volume $V \rightarrow \infty$ is a cubic box with periodic boundary conditions whose size should be taken to infinity to model the homogeneous system, while keeping the thermodynamic intensive quantities finite, such as the density. The first term in the Hamiltonian corresponds to the kinetic energy of fermions with equal mass, while the last term is a two-body interaction between fermions with opposite spin, that corresponds to a contact interaction $U(\vec{x}- \vec{r}) = g \delta^{(3)}(\vec{x}- \vec{r})$. Since the total momentum is conserved by this Hamiltonian, for algebraic calculations it is useful to write the field operators in terms of creation and annihilation operators of fermions in a free wave vector state $\vec{k}$.\\

The contact interaction is an approximate model used at low energies and when the separation between particles is large, in the diluted regime. This interaction introduces a so-called ultraviolet divergence for large wave vectors, in the high energy regime. As the theory is made to model low-energy physics, we know that high energy components should have a small contribution. To remove the divergence we need to find another well-defined physical quantity that is related to the same coupling constant $g$. The usual way is to use the two-body scattering problem for finding a relation between the coupling constant of the two-body interaction with the s-wave scattering length $a_s$, a quantity that in the low-energy regime determines the cross-section that can be measured in the laboratory. In this two-body problem, we find that the relation has a similar ultraviolet divergence \cite{scattering_randeria,DellAnna_critical_temp,strinatibcs,ohashibcs,tesis_bartenstein},
\begin{equation}\label{eq_renormalize_s-wave}
\frac{1}{g} = \frac{m}{4 \pi \hbar^2 a_s} - \int d^{3}\vec{k} \frac{1}{2 \varepsilon_{\vec{k}}}.
\end{equation}
Here, the non-physical constant $g$ is given in terms of the s-wave scattering length $a_s$. We have also introduced the single-particle kinetic energy $\varepsilon_{\vec{k}} = \hbar^2 k ^2 /(2m)$. The last integral is an ill-defined  divergent integral, which reveals the non-physical behavior of the coupling constant $g$. However, this divergence from the two-body problem, is useful for canceling a divergence that arises in the many-body problem.\\

\section{Partition function in the Grand Canonical ensemble}\label{sec_grand_ensemble}

The calculation of many-body properties is difficult due to the high number of degrees of freedom. Additionally, in the quantum regime the indistinguishability introduces algebraic complications to satisfy the symmetric o antisymmetric eigenfunctions. However, the thermodynamic limit allows us to simplify theoretical calculations by identifying the main terms that determine observable properties. For example, we can neglect terms that vanish when the number of particles $N$ and volume $V$ increase $N,V \rightarrow \infty$. We can approximate discrete sums by integrals, which allow the use of a broader set of analytical techniques \cite{Fetter_quantum}. Also, in the thermodynamic limit, we can identify the main mechanisms that determine the emergence of physical phenomena, such as superfluidity or critical phenomena \cite{book_ma}. One of these techniques that allows us to study the BCS-BEC crossover with finite temperature is Gaussian fluctuations \cite{sa_de_melo-cross-glt}. It is a technique for estimating thermodynamic quantities by considering small deviations around the mean-field values. Retaining terms up to second order make the partition function become a Gaussian functional integral \cite{Stoof2009ultracold,tempere2007path,Tempere_article_path}.\\

All the thermodynamic properties can be obtained from the partition function of a given Hamiltonian $\hat{H}$. In the grand canonical ensemble, the partition function is given by \cite{Stoof2009ultracold}
\begin{equation}
\Xi = \text{Tr}[e^{- \beta (\hat{H} - \mu \hat{N}) }],
\end{equation}
where we have introduced the particle-number operator $\hat{N}$ and the chemical potential $\mu$ for the balanced case $N_{\uparrow} = N_{\downarrow} = N/2$. The calculation of this trace is a difficult task that can only be achieved for a few cases, where a suitable choice of basis states allows us to sum over all states \cite{book_pathria,book_landau_stat1}. Particularly, in an interacting many-body system, the interaction term is difficult to manipulate for performing the trace. However, approximations that allow us to estimate the physical properties have been succesfully developed, although some techniques remain to be improved or rigorously formalized \cite{Fetter_quantum, Stoof2009ultracold, Mahan1990many, Salasnich_Gaussian,Duncan_conceptual}. A suitable choose of basis that has given rise to quantum field theory corresponds to the coherent states of the field operators. Such a basis can be labeled using space representation, a characteristic that all physical systems have, or with quantum numbers, such as wave vectors. The completeness relation of the coherent states allows us to obtain a partition function in terms of Grassmann variables for the fermionic case under consideration \cite{Stoof2009ultracold},
\begin{equation}\label{eq_part_func_coherent}
\Xi = \int d[\phi^*] d[\phi]  e^{-(\phi | \phi) } \bra{- \phi} e^{- \beta (\hat{H} - \mu  \hat{N})} \ket{\phi},
\end{equation}
where we have introduced the inner product \cite{Stoof2009ultracold}
\begin{equation}
(\phi | \phi) = \sum_{\alpha} \int d^{3}\vec{x} \; \phi_{\alpha}^{*}(\vec{x})  \phi_{\alpha}(\vec{x}).
\end{equation}
The minus sign inside the bra $\bra{- \phi}$ in equation \eqref{eq_part_func_coherent} comes from the anticommutation of the Grassmann variable \cite{Stoof2009ultracold}, which is important for maintaining agreement with the anticommutation relations of fermionic operators.\\

The integral of the partition function in equation \eqref{eq_part_func_coherent} is given in terms of matrix elements in the coherent state basis. We can identify the analogy between the density matrix operator $e^{- \beta (\hat{H} - \mu \hat{N})}$ and the evolution operator for an effective time-independent Hamiltonian $\hat{\Omega} = \hat{H} - \mu \hat{N}$ during an imaginary time given by $t= - i \hbar \beta$. Calculating the action of this grand canonical operator is still difficult. Nevertheless, the action can be approximated for small time steps $\Delta \tau$, which give a matrix element \cite{Stoof2009ultracold}
\begin{equation}
\bra{\phi_{j}} e ^{-\Delta \tau (\hat{H} - \mu \hat{N} )} \ket{\phi_{j-1}} \approx \langle \phi_{j}|\phi_{j-1}\rangle (1 - \Delta \tau \Omega[\phi_{j}^{*} , \phi_{j-1}]/ \hbar ) \approx  e^{ (\phi_{j} | \phi_{j-1} )} \text{exp} [ - \Delta \tau \Omega[\phi_{j}^{*} , \phi_{j-1}]/ \hbar ],
\end{equation}
where we have introduced the grand-canonical functional $ \Omega[\phi_{j}^{*} , \phi_{j-1}] = \; \langle \phi_{j} | (\hat{H} - \mu \hat{N} ) | \phi_{j-1} \rangle / \langle \phi_{j} |\phi_{j-1} \rangle $. We can recover the continuum limit by increasing the number of points $M \rightarrow \infty$ to obtain an expression for the partition function in terms of an integral over imaginary time,
\begin{equation}
\Xi = \int d[\phi^*] d[\phi]  e^{-S[\phi^*, \phi]/ \hbar},
\end{equation}
where the integral over imaginary time has been introduced in the so-called action \cite{Stoof2009ultracold}
\begin{equation}\label{eq_free_action_balanced}
S[\phi^{*} , \phi] = \int_{0}^{\hbar \beta}  d \tau \Bigg[ \Omega[\phi^{*}(\tau^{+}) , \phi(\tau)] + \sum_{\alpha} \int_{V} d^{3}\vec{r} \phi_{\alpha}^{*}(\vec{r},\tau^{+}) \hbar \frac{\partial}{\partial \tau} \phi_{\alpha}(\vec{r},\tau)  \Bigg].
\end{equation}
The grand-canonical functional for the balanced case, with $N_{\uparrow} = N_{\downarrow} = N/2$, is
\begin{equation}
\begin{split}
\Omega[\phi^{*}(\tau^{+}), \phi (\tau)] = & \sum_{\alpha = \uparrow, \downarrow} \int_{V} d^{3}\vec{r} \; \phi_{\alpha}^{*}(\vec{r}, \tau^{+})  \Bigg[ - \frac{\hbar^2}{2m} \nabla^2 - \mu  \Bigg] \phi_{\alpha}(\vec{r}, \tau)\\
& + \int_{V} d^{3}\vec{r} \; g \phi_{\uparrow}^{*}(\vec{r}, \tau^{+}) \phi_{\downarrow}^{*}(\vec{r}, \tau^{+}) \phi_{\downarrow}(\vec{r}, \tau) \phi_{\uparrow}(\vec{r}, \tau).
\end{split}
\end{equation}
For the noninteracting case, when $g=0$, we would be able to identify the functional integral as a well-known Gaussian integral, which would lead to an explicit expression of the partition function. However, in our case, the interaction term makes the integration difficult because the term has a higher order in the fields. The Hubbard-Stratonovich transformation is an analytical technique that allows us to write the two-body interaction in terms of one-body terms coupled to an auxiliary bosonic field, at the expense of having to integrate over the auxiliary variable. The advantage of rewriting the partition function is that we can perform the integrals over the Grassmann fields, that were difficult before the transformation, and transfer the difficulty to the auxiliary field, where we can use some physical approximation, such as small deviations from the mean-field approximation. We introduce the auxiliary pairing field $\Delta (\vec{r}, \tau)$ using the Hubbard-Stratonovich transformation \cite{Stoof2009ultracold,stratonovich1957method,Hubbard_transf}
\begin{equation}\label{eq_Hubbard-Stratonovich}
1 = \int d[\Delta^*] d [\Delta]  \text{exp} \Bigg[ \frac{1}{\hbar} (\Delta - g \phi_{\downarrow} \phi_{\uparrow} | g^{-1} | \Delta - g \phi_{\downarrow} \phi_{\uparrow} )   \Bigg],
\end{equation}
where, following \cite{Stoof2009ultracold}, we have introduced the notation
\begin{equation}\label{eq_notation_short_HS}
(\Delta - g \phi_{\downarrow} \phi_{\uparrow} | g^{-1} | \Delta - g \phi_{\downarrow} \phi_{\uparrow} ) = \int_{0}^{\hbar \beta} d \tau \int_{V} d^3 \vec{r} [\Delta^{*} (\vec{r},\tau) - g \phi_{\uparrow}^{*}(\vec{r},\tau)  \phi_{\downarrow}^{*}(\vec{r},\tau) ] g^{-1} [\Delta (\vec{r},\tau) - g \phi_{\uparrow}(\vec{r},\tau)  \phi_{\downarrow}(\vec{r},\tau) ],
\end{equation}
and the measure $d[\Delta^{*}] d[\Delta]$ contains the normalization factor for obtaining the unity from the functional integral in equation \eqref{eq_Hubbard-Stratonovich}. The auxiliary field is a bosonic field that has time periodic boundary conditions \cite{Altland_Simons_2023}. It is convenient to write this equation in terms of Green's functions because it will allow us to decouple the fields from the differential operators, which is good for algebraic manipulation when we introduce Nambu spinors. In Appendix \ref{appendx_action_greens}, we show how to introduce the Green's function using integration by parts and the boundary conditions, which are antiperiodic in time, and periodic in space. The new action is given by \cite{Stoof2009ultracold}
\begin{equation}\label{eq_action_HS}
\begin{split}
S[\Delta^{*} , \Delta, \phi^{*} , \phi] = & - \int_{0}^{\hbar \beta}  d \tau \int_{V} d^{3}\vec{r} \; \frac{|\Delta (\vec{r},\tau)|^2}{g} - \hbar \int_{0}^{\hbar \beta} d \tau \int_{V}  d^{3}\vec{r} \int_{0}^{\hbar \beta} d t  \int  d^{3}\vec{x} \\
& \times [ \phi_{\uparrow}^{*}(\vec{r},\tau^{+}) \, , \,  \phi_{\downarrow}(\vec{r},\tau) ] \mathbf{G}^{-1}(\vec{r},\tau; \vec{x},t) \begin{bmatrix}
\phi_{\uparrow}(\vec{x},t) \\ \phi^{*}_{\downarrow}(\vec{x},t^{+})
\end{bmatrix} ,
\end{split}
\end{equation}
where we have written explicitly the Nambu spinors, and we have introduced the Green's function matrix,
\begin{equation}
\mathbf{G}^{-1}(\vec{r},\tau; \vec{x},t) = \begin{pmatrix}
G_{0}^{-1}(\vec{r},\tau; \vec{x},t) & - \Delta (\vec{r},\tau) \delta^{(3)}(\vec{r}- \vec{x}) \delta (\tau - t)/\hbar \\
- \Delta^{*} (\vec{r},\tau) \delta^{(3)}(\vec{r}- \vec{x}) \delta (\tau - t)/\hbar  &  -G_{0}^{-1}(\vec{x},t; \vec{r},\tau)
\end{pmatrix}.
\end{equation}
The non-interacting one-body Green's function is defined by the convention \cite{Stoof2009ultracold}
\begin{equation}\label{eq_free_green_func}
G_{0}^{-1}(\vec{r},\tau; \vec{x},t)  = - \frac{1}{\hbar} \Bigg[ \hbar \frac{\partial}{\partial \tau} - \frac{\hbar^2}{2 m}\nabla^2 - \mu  \Bigg]  \delta^{(3)}(\vec{r} - \vec{x}) \delta(\tau - t),
\end{equation}
where we made use of the balanced case, $N_{\uparrow} = N_{\downarrow}$, to define a single Green's function $G_{0}$ with chemical potential $\mu$. The differential operators acting on the spatial and temporal Dirac deltas are vital for introducing Nambu spinors in space-time representation because when we complete the expression of the free Green's function we can rearrange the order of the fields. Then, using the action given in equation \eqref{eq_action_HS}, the partition function becomes
\begin{equation}
\Xi = \int d[\phi^*] d[\phi] \int d[\Delta^*] d[\Delta]  e^{-S[\Delta^*, \Delta , \phi^*, \phi]/ \hbar}.
\end{equation}

As mentioned, the advantage of the Hubbard-Stratonovich transformation is that we can perform the integrals in the fermionic fields because it has become a Gaussian integral in terms of Grassmann variables. Hence, we obtain \cite{DellAnna_critical_temp,Salasnich_Gaussian}
\begin{equation}\label{eq_action_after_int}
S_{\text{eff}}[\Delta^{*},\Delta] = - \int_{0}^{\hbar \beta}  d \tau \int d^{3}\vec{r} \; \frac{|\Delta (\vec{r},\tau)|^2}{g} - \hbar \; \text{Tr}[ \text{ln} (|- \mathbf{G}^{-1}|_{\alpha} )] + \hbar \beta \sum_{\vec{k}}(\varepsilon_{\vec{k}} - \mu) ,
\end{equation}
where $| \cdot |_{\alpha}$ indicates the determinant over the Nambu components and the trace of a matrix $M(\vec{r},\tau; \vec{x},t)$ with continuous elements is defined as \cite{Stoof2009ultracold}\footnote{We could have written a single operation that includes the Nambu space too,
\begin{equation*}
S_{\text{eff}}[\Delta^{*},\Delta] = - \int_{0}^{\hbar \beta}  d \tau \int d^{3}\vec{r} \; \frac{|\Delta (\vec{r},\tau)|^2}{g} - \hbar \; \text{Tr}[ \text{ln} (- \mathbf{G}^{-1} )] + \hbar \beta \sum_{\vec{k}}(\varepsilon_{\vec{k}} - \mu) ,
\end{equation*}
with
\begin{equation*}
\text{Tr}[M] = \sum_{\alpha}\int_{0}^{\hbar \beta} d \tau \int_{V} d^{3} \vec{r} \; M_{\alpha, \alpha}(\vec{r},\tau; \vec{r},\tau)
\end{equation*}
}
\begin{equation}
\text{Tr}[M] = \int_{0}^{\hbar \beta} d \tau \int_{V} d^{3} \vec{r} \; M(\vec{r},\tau; \vec{r},\tau)
\end{equation}
or, since the trace of a matrix is independent of the basis, we also have
\begin{equation}
\text{Tr}[M] = \sum_{\vec{k}} \sum_{\omega_n} M(\vec{k}, \omega_n),
\end{equation}
with $ M(\vec{k}, \omega_n) $ the representation in wave vector and Matsubara frequency space for the homogeneous case with time invariance. The last term in the action given in equation \eqref{eq_action_after_int} comes from changing the temporal shift in the fields $[\phi_{\uparrow}(\vec{x},t) , \phi^{*}_{\downarrow}(\vec{x},t^{+}) ]^{T} \rightarrow [\phi_{\uparrow}(\vec{x},t^{+}) , \phi^{*}_{\downarrow}(\vec{x},t)]^{T}$, which is required for an adequate identification of a Gaussian integral. Also, this term can be obtained by carefully handling the time-shift in frequency space \cite{tempere2007path,Tempere_article_path,Salasnich_tutor_path_int}. \\

\section{Gaussian fluctuations in the partition function}\label{sec_gaussian_fluc}

After writing the partition function with the effective action $S_{\text{eff}}[\Delta^{*},\Delta]$ we can compare with the variational mean-field approach \cite{diat_Leggett} and identify corrections that are called Gaussian fluctuations \cite{Stoof2009ultracold}, since they are quadratic in the auxiliary field.\\

We can write the Green's function matrix in terms of a self energy, which carries the information of the interaction between fermions, assumed to be small compared with the kinetic energy \cite{Stoof2009ultracold},
\begin{equation}
\mathbf{G}^{-1} = \mathbf{G}_{0}^{-1} - \mathbf{\Sigma} = \mathbf{G}_{0}^{-1} (\mathbb{I} - \mathbf{G}_{0} \mathbf{\Sigma}),
\end{equation}
where we have defined the diagonal free Green's function matrix
\begin{equation}
\mathbf{G}_{0}^{-1} (\vec{r},\tau; \vec{x},t) = \begin{pmatrix}
G_{0}^{-1}(\vec{r},\tau; \vec{x},t) & 0 \\
0 & -G_{0}^{-1}(\vec{x},t; \vec{r},\tau)
\end{pmatrix}
\end{equation}
with $G_{0}^{-1}(\vec{r},\tau; \vec{x},t)$ a Green's function for the balanced case, and we have also defined the self-energy matrix \cite{Stoof2009ultracold}
\begin{equation}
\mathbf{\Sigma}(\vec{r},\tau; \vec{x},t) = \begin{pmatrix}
0 &  \Delta (\vec{r},\tau) \delta^{(3)}(\vec{r}- \vec{x}) \delta (\tau - t)/\hbar \\
 \Delta^{*} (\vec{r},\tau) \delta^{(3)}(\vec{r}- \vec{x}) \delta (\tau - t)/\hbar  &  0
\end{pmatrix}.
\end{equation}
We can write the action as a series in the self energy
\begin{equation}
\begin{split}
S_{\text{eff}}[\Delta^{*},\Delta] &= -  \; \hbar \beta V \frac{|\Delta _{0}|^2}{g} - \hbar \; \text{Tr}[ \text{ln} (- \mathbf{G}_{0}^{-1} )] - \hbar \; \text{Tr}[ \text{ln} (\mathbb{I} - \mathbf{G}_{0} \mathbf{\Sigma})] + \hbar \beta \sum_{\vec{k}}(\varepsilon_{\vec{k}} - \mu) \\
&= -  \; \hbar \beta V \frac{|\Delta _{0}|^2}{g} - \hbar \; \text{Tr}[ \text{ln} (- \mathbf{G}_{0}^{-1} )] - \hbar \;  \sum_{n=1}^{\infty} \frac{\text{Tr}[ ( \mathbf{G}_{0} \mathbf{\Sigma})^n ] }{n}  + \hbar \beta \sum_{\vec{k}}(\varepsilon_{\vec{k}} - \mu) 
\end{split}
\end{equation}
where we assumed a constant auxiliary field $\Delta(\vec{r},\tau) = \Delta_0$, which agrees with the mean-field approach for the s-wave interaction \cite{diat_Leggett,Salasnich_tutor_path_int}. In the last equality we have used the series expansion of the logarithm $ \text{ln} (\mathbb{I} - \mathbf{G}_{0} \mathbf{\Sigma}) $. We can see that the trace of the first term $n=1$ vanishes because in the Nambu space the matrix $( \mathbf{G}_{0} \mathbf{\Sigma})$ becomes antidiagonal \cite{DellAnna_critical_temp}. If we neglect the contributions from the self-energy matrix, we recover the mean-field result \cite{DellAnna_critical_temp,Ortiz,diat_Leggett}. Then, the next order term is the one with $n=2$. It is worth pointing out that in this path-integral approximation the Grand potential energy of the system $\Omega$ is written in terms of the non-physical coupling constant $g$. Hence, a  renormalization procedure is necessary for calculating the energy \cite{Tempere_article_path}. In contrast, in the BCS-Leggett variational approach the grand potential energy emerges as a well-defined quantity in terms of thermodynamic variables \cite{juan_spatial}.\\

We can introduce small deviations from the mean-field result by considering a small variation around the mean-field value $\Delta (\vec{r},\tau) = \Delta_0 + \eta(\vec{r},\tau)$ \cite{Tempere_article_path}. We consider small variations up to second order in the expansion of the action,
\begin{equation}
S_{\text{eff}}[\eta^{*},\eta] = S_{MF} + \delta S + \delta^2 S
\end{equation}
Since the action is proportional to the free energy, it should correspond to a minimum. The first order variation should be zero $\delta S = 0$, a condition that gives rise to the gap equation \cite{DellAnna_critical_temp}. The quadratic term in the fluctuations allows us to identify a Gaussian integral in the deviations $\eta, \eta^{*}$ (that is why the name Gaussian fluctuations). We will not give a full detail of the derivation of the equations, but point out that a very complete presentation can be found in \cite{DellAnna_critical_temp}, which can be complemented with other references such as \cite{Salasnich_tutor_path_int}. At the end we will have to replace the nonphysical coupling constant $g$ in favor of the s-wave scattering length, using the relation given in equation \eqref{eq_renormalize_s-wave}. From the cancellation of the first order variation $\delta S =0$ we find the gap equation \cite{diat_Leggett,BCS_theory,Ortiz}. For simplicity, we will assume the critical temperature case $\beta = 1 /(k_B T_c)$ and use the value $\Delta = 0$ at the normal-superfluid phase transition to write the gap equation,
\begin{equation}
- \frac{m}{4 \pi \hbar^2 a_s} = \frac{1}{2 \pi^2} \int_{0}^{\infty} d k \; k^2 \Bigg[ \frac{\text{tanh}(\beta \xi_{k}/2)}{2 \xi_{\vec{k}}} - \frac{1}{2 \varepsilon_{\vec{k}}} \Bigg],
\end{equation}
where we have already renormalized the coupling constant $g$ and we have grouped the Fermi distribution terms in the hyperbolic tangent. For simplicity, we have introduced the kinetic energy with respect to the chemical potential $\xi_{\vec{k}} = \hbar^2 k^2 /(2m) - \mu$. We have also made use of the thermodynamic limit to write the sum over wave vectors as an integral, by taking the limit of the volume $V \rightarrow \infty$. As usual, in the grand canonical ensemble, we have an equation of state for the average density $n = - \partial (\Omega/V) / \partial \mu$ that determines the chemical potential,
\begin{equation}
n = \frac{1}{2 \pi^2} \int_{0}^{\infty} d k \; k^2  \Bigg[ 1 - \text{tanh}(\beta \xi_{k}/2)  \Bigg] + n_{G}
\end{equation}
where we have defined the density $n = N/V$ and we have introduced the Gaussian correction to the density $n_{G}$. The first term on the right hand side can be identified with the density of the mean-field theory $n_{MF}$. We can identify that the first integral corresponds to the mean-field value, while the last one corresponds to terms that come from the Gaussian fluctuations. We name this the Gaussian correction to the density \cite{sa_de_melo-cross-glt},
\begin{equation}\label{eq_Gaussian_fluct_literature}
n_{G} = \frac{1}{2^3 \pi^4 } \int d^{3}\vec{q} \int_{-\infty}^{\infty} \frac{\hbar d \omega}{\pi} \; n_{B}(\omega) \frac{\partial \delta }{\partial \mu} (\vec{q}, \omega)
\end{equation}
where the phase $\delta(\vec{q},\omega)$ is defined by the inverse vertex
\begin{equation}\label{eq_inv_vertex_mag_phase}
\Gamma ^{-1} (\vec{q}, \omega) = |\Gamma (\vec{q}, \omega) |^{-1} e^{-i \delta (\vec{q}, \omega)}.
\end{equation}
and the Bose distribution is
\begin{equation}
n_{B}(\omega) = \frac{1}{e^{\beta \hbar \omega} -1 }
\end{equation}
The renormalized inverse vertex is determined by \cite{sa_de_melo-cross-glt}
\begin{equation}\label{eq_inverse_vertex1}
\Gamma^{-1}(\vec{q}, \omega + i \epsilon) = \frac{1}{(2\pi)^3} \int d^{3}\vec{k} \Bigg[ \frac{1 - n_{F}(\xi_{\vec{k}}) - n_{F}( \xi_{\vec{k} + \vec{q}} )}{ \omega + i \epsilon - \xi_{\vec{k}} - \xi_{\vec{k} + \vec{q}}} + \frac{1}{2 \varepsilon_{\vec{k}}} \Bigg] - \frac{m}{4 \pi \hbar^2 a_s},
\end{equation}
with $n_{F}(\xi) = [\text{exp}(\beta \xi) + 1]^{-1}$, the Fermi distribution. The weakly interacting regime, corresponding to the BCS limit, is obtained when $1/(k_F a_s) \rightarrow - \infty$. On the other hand, the strongly interacting BEC limit corresponds to $1/(k_F a_s) \rightarrow +\infty$.\\

We can also write the Gaussian correction to the density in terms of Matsubara frequency sums \cite{sa_de_melo-cross-glt,DellAnna_critical_temp},
\begin{equation}\label{eq_Gaussian_Matsubara}
n_{G} = -\frac{1}{\beta (2 \pi)^3 } \int d^{3}\vec{q} \sum_{n \in 2 \mathbb{Z}}   \frac{\partial }{\partial \mu} \text{ln}[ \Gamma^{-1}(\vec{q}, i \omega_n)].
\end{equation}
The Matsubara frequencies $\omega_n = \pi n /(\hbar \beta)$, with $n$ an even number $2 \mathbb{Z}$, represent the Fourier series of the auxiliary bosonic field $\Delta (\vec{r}, \tau )$ \cite{Stoof2009ultracold}. Notice that we are using the inverse vertex of equation \eqref{eq_inverse_vertex1} but evaluated at the Matsubara frequencies $\omega + i \epsilon \rightarrow i \omega_n$, i.e a Wick rotation. In fact, equation \eqref{eq_inverse_vertex1} is the analytic continuation in the complex plane. In the next section we will show that the inverse vertex depends on the norm of the wave vector $q = |\vec{q}|$, which will allow us to integrate over the angular variables in equation \eqref{eq_Gaussian_fluct_literature}. While the gap and number equations are well-known in the literature, their numerical solution requires a careful implementation. We can see that calculating the partial derivative of the phase $\partial \delta(\vec{q},\omega) / \partial \mu$ requires several operations, which decreases the numerical stability of the solutions. Also, the improper integrals or the infinite Matsubara sum have to be carefully performed.\\

\section{Numerical evaluation of the equations}\label{sec_numerical_evaluation}

We will show the subtleties that arise in the computation of the gap and number equations. We will write expressions that are more numerically stable, such as the one for evaluating the phase of the inverse vertex in equation \eqref{eq_Gaussian_fluct_literature}. We will also use a theoretical treatment for dealing with the numerical evaluation, such as the handling of the small pole displacement  that gives rise to singularities that can be addressed with the Sokhotskii-Plemelj theorem, while others require a careful evaluation of limits with L'Hôpital's rule. Also, the evaluation of improper integrals requires a careful chose of the cutoff, which should be larger than characteristic magnitudes of each integrand. For evaluating Matsubara frequency sums care must be taken by using the regulator that corresponds to the time ordering. Also, we can accelerate the convergence of the sums by estimating the value of the tails of the sums. Finally, we discuss the self-consistent solution of the gap and number equations.\\

\subsection{Scaled equations and phase derivative}

For calculating the phase derivative $\partial \delta / \partial \mu $ in the equation of the inverse vertex \eqref{eq_Gaussian_fluct_literature} it would be tempting to calculate the inverse vertex and then calculate the phase using an argument function. While, this is technically correct, the numerical stability becomes more difficult because the continuity of the phase is not guaranteed for different values of the parameters $(\tilde{q},\tilde{\beta}, \tilde{\mu})$. However, we can identify the phase derivative as the imaginary component of the logarithmic derivative of the inverse vertex \cite{Marsden1999basic},
\begin{equation}\label{eq_phase_derivative}
\frac{ \partial \delta  }{ \partial \mu} = - \text{Im} \Bigg[ \frac{\partial}{\partial \mu} \text{ln}(\Gamma^{-1}) \Bigg] =  -\text{Im} \Bigg[ \frac{\partial_{\mu} \Gamma^{-1}}{\Gamma^{-1}}   \Bigg],
\end{equation}
which can be shown by substituting equation \eqref{eq_inv_vertex_mag_phase} on the last equation. Calculating the quotient and then extracting the imaginary part is more stable than using the argument function. Differently, the phase would be restricted to a particular branch cut, and due to the periodicity of $2 \pi$ in the phase, we might have problems calculating a numerical derivative $\partial \delta / \partial \mu$. With the quotient, we can also identify a key value of the inverse vertex; notice that we have divided by $\Gamma^{-1}$. Hence, care must be taken with points where $\Gamma^{-1}=0$, which would give singularities in the integrals over frequency $\omega$ and momentum $q$. On the BEC side, these singularities will determine most of the density corrections from the Gaussian fluctuations.\\

For avoiding the use of extremely small quantitites, it is convenient to scale the equations and write them in dimensionless form. Here we will scale the equations with the Fermi energy of a noninteracting gas $\varepsilon_F = \hbar^2 k_F ^2 /(2m) = \hbar \omega_F$. Particularly, the total density is $n = k_F^3/(3 \pi^2)$. Later, we will address the gap and number equations in scaled form. First, we will focus on the Gaussian correction to the density in terms of the vertex function in scaled form
\begin{equation}\label{eq_Gaussian_fluct_inv_vert}
\tilde{n}_{G} = - \frac{3}{2 \pi } \int_{0}^{\infty} d\tilde{q} \; \tilde{q}^2 \, \int_{-\infty}^{\infty}  d \tilde{\omega} \; n_{B}(\tilde{\omega}) \; \text{Im} \Bigg[ \frac{\partial_{\tilde{\mu}} \tilde{\Gamma}^{-1}}{\tilde{\Gamma}^{-1}}   \Bigg].
\end{equation}
where the tilde denotes scaled variables $\tilde{n}_{G} = n_{G} / n $, $\tilde{\mu} = \mu / \varepsilon_F$, $\tilde{q} = q / k_F$, and $ \tilde{\Gamma}^{-1} = 4 \pi \hbar^2 \Gamma^{-1}/(m k_F) $. We can identify a contribution from the vacuum in the inverse vertex $\tilde{\Gamma}^{-1}_{\text{vac}} (\tilde{q}, \tilde{\omega} + i \epsilon) $ in equation \eqref{eq_inverse_vertex1}, given by terms that do not involve the Fermi distribution $n_F(\xi)$, which can be integrated explicitly:
\begin{equation}
\tilde{\Gamma}^{-1}_{\text{vac}} (\tilde{q}, \tilde{\omega} + i \epsilon) = \frac{2}{\pi} \int_{0}^{\infty} d \kappa \Bigg[ \frac{2 \kappa^2 }{\tilde{\omega} + i \epsilon - 2 (\kappa^2 + \tilde{q}^2 /4 - \tilde{\mu}) } +1 \Bigg] - \frac{1}{k_F a_s} = - \frac{1}{\pi} \int_{0}^{\infty} d \kappa \Bigg[ \frac{2 \kappa_0^{2} }{\kappa^2 - \kappa_0^{2} } \Bigg] - \frac{1}{k_F a_s}
\end{equation}
where we are using the auxiliary variable $\kappa_0^{2} = (\tilde{\omega}+ i \varepsilon)/2 - \tilde{q}^2/4 + \tilde{\mu}$, with $\tilde{\omega} = \omega / \omega_F$ and $\kappa = k /k_F$. This corresponds to an elementary integral, which gives
\begin{equation}\label{eq_vacuum_inv_vertex}
\tilde{\Gamma}^{-1}_{\text{vac}} (\tilde{q}, \tilde{\omega} + i \epsilon) = \sqrt{\frac{\tilde{q}^2}{4} -\tilde{\mu} - \frac{(\tilde{\omega} + i \epsilon)}{2} } - \frac{1}{k_F a_s}.
\end{equation}
Upon substitution, the total inverse vertex function finally becomes
\begin{equation}\label{eq_inverse_vertex2}
\tilde{\Gamma}^{-1} (\tilde{q}, \tilde{\omega} + i \epsilon) = \sqrt{\frac{\tilde{q}^2}{4} -\tilde{\mu} - \frac{(\tilde{\omega} + i \epsilon)}{2} } - \frac{1}{k_F a_s} +  \frac{2}{\pi} \int_{0}^{\infty} d \kappa \Bigg[ \frac{\kappa^2 F (\kappa, \tilde{q}, \tilde{\beta}, \tilde{\mu})}{\tilde{\omega} + i \epsilon - 2 (\kappa^2 + \tilde{q}^2 /4 - \tilde{\mu}) }  \Bigg] 
\end{equation}
where $\tilde{A} = \kappa^2 + \tilde{q}^2 / 4 - \tilde{\mu}$ and $\tilde{B}= \kappa q$ and we have also defined
\begin{equation}\label{eq_F_integrand}
F (\kappa, \tilde{q}, \tilde{\beta}, \tilde{\mu}) = \begin{cases}\displaystyle   \frac{2}{\tilde{\beta} \tilde{B}}  \text{ln} \Bigg[ \frac{\text{exp}(- \tilde{\beta} \tilde{A} - \tilde{\beta}\tilde{B} ) + 1 }{\text{exp}(- \tilde{\beta} \tilde{A} + \tilde{\beta}\tilde{B} ) + 1}  \Bigg]  \text{ if } \kappa \tilde{q} \neq 0,\\\\
\displaystyle - 4 n_{F}(\tilde{A}) \text{ if } \kappa \tilde{q} = 0.
\end{cases}
\end{equation}
We have also introduced the Fermi distribution
\begin{equation}
n_{F}(\tilde{A}) = \frac{1}{\text{exp}(\tilde{\beta} \tilde{A}) + 1}.
\end{equation}
As a simple observation, we can note that the function $ F (\kappa, \tilde{q}, \tilde{\beta}, \tilde{\mu}) $ cannot become zero because $n_{F}(\tilde{A})>0$ and the case with $\kappa \tilde{q} \neq 0$ does not have a zero. Also, notice that this function has an exponential decay in $\kappa^2$, which helps in the numerical convergence of the integral in equation \eqref{eq_inverse_vertex2}, which will allow us to analyze the behavior of Matsubara frequency sums. The nonzero behavior of $F (\kappa, \tilde{q}, \tilde{\beta}, \tilde{\mu})$ reveals a complicated interplay between the vacuum terms $\tilde{\Gamma}^{-1}_{\text{vac}}$ and the rest of terms, allowing the emergence of a pole in $1 / \tilde{\Gamma}^{-1}$ in the Gaussian fluctuations of the density. Later, we will come back to the analysis of the poles $\tilde{\Gamma}^{-1}=0$.\\

To evaluate numerically the square root in equation \eqref{eq_inverse_vertex2} when $\epsilon \rightarrow 0$, we can notice that when its argument is close to the negative real axis $\text{Re}[ \tilde{q}^2/4 -\tilde{\mu} - (\tilde{\omega} + i \epsilon)/2 ] < 0$, the  displacement $- i \epsilon/2$ makes the argument approach the branchcut from below, so the argument $\text{arg}[ \tilde{q}^2/4 -\tilde{\mu} - (\tilde{\omega} + i \epsilon)/2 ] \rightarrow  - \pi$. Hence, the square root adopts different values:
\begin{equation}
\sqrt{\frac{\tilde{q}^2}{4} -\tilde{\mu} - \frac{(\tilde{\omega} + i \epsilon)}{2} } = \begin{cases}
\sqrt{\frac{\tilde{q}^2}{4} -\tilde{\mu} - \frac{\tilde{\omega} }{2} } \;\text{ if } \frac{\tilde{q}^2}{4} -\tilde{\mu} - \frac{\tilde{\omega} }{2} \geq 0,\\\\
- i \sqrt{ \Big| \frac{\tilde{q}^2}{4} -\tilde{\mu} - \frac{\tilde{\omega} }{2} \Big| } \; \text{ if } \frac{\tilde{q}^2}{4} -\tilde{\mu} - \frac{\tilde{\omega} }{2} < 0.\\
\end{cases}
\end{equation}

To calculate the integral that defines the inverse vertex in equation \eqref{eq_inverse_vertex2}, we need to analyze the integrand and consider cases depending on pole displacements. Let us name
\begin{equation}
I_{g}(\tilde{\beta}, \tilde{\mu}, \tilde{q}, \tilde{\omega}) = \int_{0}^{\infty} d \kappa \Bigg[ \frac{\kappa^2 F (\kappa, \tilde{q}, \tilde{\beta}, \tilde{\mu})}{\tilde{\omega} + i \epsilon - 2 (\kappa^2 + \tilde{q}^2 /4 - \tilde{\mu}) }  \Bigg] = - \frac{1}{2} \int_{0}^{\infty} d \kappa \Bigg[ \frac{\kappa^2 F (\kappa, \tilde{q}, \tilde{\beta}, \tilde{\mu})}{\kappa^2 - \kappa_0^2 }  \Bigg]
\end{equation}
where $\kappa_0^2 = \tilde{\omega}/2 + i \epsilon - \tilde{q}^2/4 + \tilde{\mu}$, with $\epsilon \rightarrow 0$. We can see that there is a divergence when the denominator becomes zero, that is, when $\kappa^2 = \kappa_0^2 >0$. Hence, for $ \text{Re}[\kappa_0^2]  \leq 0$ we can integrate directly the expression, since the integral is over positive values. However, for $\text{Re}[\kappa_0^2] >0$ first we need to extract the contribution from the pole. We can divide by cases
\begin{equation}
I_g (\tilde{\beta}, \tilde{\mu}, \tilde{q}, \tilde{\omega}) = \begin{cases}
I_{g}^{-} \text{ if } \text{Re}[\kappa_0^2]  \leq 0,\\
I_{g}^{+} \text{ if } \text{Re}[\kappa_0^2]  > 0.
\end{cases}
\end{equation}
where
\begin{equation}
I_{g}^{-} = - \frac{1}{2} \int_{0}^{\infty} d \kappa \Bigg[ \frac{\kappa^2 F (\kappa, \tilde{q}, \tilde{\beta}, \tilde{\mu})}{\kappa^2 - \kappa_0^2 }  \Bigg]_{\epsilon = 0},
\end{equation}
which can be numerically integrated directly because there is no singularity in the integration interval, while
\begin{equation}\label{eq_Ig_plus}
\begin{split}
I_{g}^{+} = & - \frac{1}{2} r_0^2 F (r_{0}, \tilde{q}, \tilde{\beta}, \tilde{\mu}) \Bigg(\frac{i \pi}{2 r_0}\Bigg)\\
& - \frac{1}{2} \int_{0}^{r_0 - \epsilon} d \kappa [\kappa^2 F (\kappa, \tilde{q}, \tilde{\beta}, \tilde{\mu}) - r_{0}^2 F (r_{0}, \tilde{q}, \tilde{\beta}, \tilde{\mu}) ] \Bigg( \frac{1}{\kappa^2 - r_0^2 } \Bigg)\\
& - \frac{1}{2} \int_{r_0 - \epsilon}^{r_0 + \epsilon} d \kappa  [ F (r_0, \tilde{q}, \tilde{\beta}, \tilde{\mu}) + \frac{r_{0}}{2}  \frac{dF}{d \kappa} (r_{0}, \tilde{q}, \tilde{\beta}, \tilde{\mu}) ]\\
& - \frac{1}{2} \int_{r_0 + \epsilon}^{\infty} d \kappa [\kappa^2 F (\kappa, \tilde{q}, \tilde{\beta}, \tilde{\mu}) - r_{0}^2 F (r_{0}, \tilde{q}, \tilde{\beta}, \tilde{\mu}) ] \Bigg( \frac{1}{\kappa^2 - r_0^2 } \Bigg)\\
& - \frac{1}{2} r_0^2 F (r_{0}, \tilde{q}, \tilde{\beta}, \tilde{\mu}) \Bigg(\frac{1}{2 r_0}\Bigg) \text{ln} \Bigg| \frac{\Lambda - r_0}{\Lambda + r_0} \Bigg|
\end{split}
\end{equation}
where, we have used the Sokhotskii-Plemelj theorem,
\begin{equation}
\frac{1}{\kappa - r_0 - i \epsilon} = i \pi \delta (\kappa - r_0) + \mathcal{P}\Bigg(\frac{1}{\kappa - r_0}\Bigg),
\end{equation}
and we are denoting the principal value with $\mathcal{P}$. For this case with $\text{Re}[\kappa_0^2] > 0$ we have separated the imaginary part of the pole displacement as $\kappa_0 = r_0 + i \epsilon$. After integration, the Dirac delta gives the first term, while the principal value was splitted into the second to fourth terms. We have specified the analytical expression for calculating a principal value, which made use of L'Hôpital's rule \cite{Marsden1999basic}. The derivative $dF/d\kappa$ can be calculated numerically or analytically. We have also introduced a small quantity $\epsilon$, which defines a small vicinity that depends on the numerical grid used for integration, which should have a few points close to $r_0$. For completeness, we have written explicitly a numerical cutoff $\Lambda$ because in practice we cannot integrate up to infinity. Notice, that the last term vanishes for $\Lambda \rightarrow \infty$. For numerical convergence the cutoff $\Lambda$ should be larger than $r_0$ and also should satisfy $\tilde{\beta}(\Lambda- \tilde{q}/2 )^2 \gg 1$ because for $\tilde{q} \neq 0$ we have $F \propto \text{exp}[- \tilde{\beta}(\kappa - \tilde{q}/2)^2] /(\kappa \tilde{q})$. The details for obtaining equation \eqref{eq_Ig_plus} are given in Appendix \ref{appendx_Ig-plus}. An important aspect that we have derived is that the inverse vertex depends on the magnitude $\tilde{q} = |\vec{q}/ \varepsilon_F|$, which allows us to justify the integration over the solid angle $\theta_q$ in equation \eqref{eq_Gaussian_fluct_inv_vert}.\\

With the expression that we have obtained for the inverse vertex, we can also calculate the derivative $\partial_{\tilde{\mu}} \tilde{\Gamma}^{-1}$ to get the value of $\text{Im}[ \partial_{\tilde{\mu}} \tilde{\Gamma}^{-1} / \tilde{\Gamma}^{-1} ]$ needed in equation \eqref{eq_Gaussian_fluct_inv_vert}. However, a numerical derivative is also suitable, provided numerical convergence has been obtained in calculating $\tilde{\Gamma}^{-1}$. We can see that the partial derivative $\partial_{\tilde{\mu}} \tilde{\Gamma}^{-1}$ has a singularity due to the vacuum contribution, that corresponds to the square root in the first term in equation \eqref{eq_inverse_vertex2}.\\

As mentioned before, we might find the case where $\tilde{\Gamma}^{-1}$ becomes zero and the integrals over frequency and momentum in the Gaussian correction to the density would have poles, which we need to identify to take them into account. Let us define the bound state frequency $\tilde{\omega}_b$, where 
\begin{equation}\label{eq_bound_freq_def}
\tilde{\Gamma}^{-1}(\tilde{q},\tilde{\omega}_b) = 0.
\end{equation}
Given the structure of the vertex, in general this equation should be solved numerically. Due to the sharpness of these singularities, a finite numerical grid might not be able to resolve the contribution from these points. This is the case when $\tilde{\omega}_b < \tilde{\omega}_{\text{th}} = \tilde{q}^2/2 - 2 \tilde{\mu}$, which makes $\text{Im}[\tilde{\Gamma}^{-1}(\tilde{q}, \tilde{\omega} + i \epsilon)] = 0$, see the square root and denominator of the integral in equation \eqref{eq_inverse_vertex2}. Since $\tilde{\Gamma}^{-1}$ becomes real below $\tilde{\omega}_{\text{th}}$, we can expect that the numerical integral of the frequency is significant in the interval $[\tilde{\omega}_{\text{th}}, \infty )$. In the following, we will analyze the singularities below the frequency $\tilde{\omega}_{\text{th}}$. At the bound frequency $\tilde{\omega}_b$ we can make a series expansion
\begin{equation}
\tilde{\Gamma}^{-1}(\tilde{q},\tilde{\omega}) = \frac{\partial \tilde{\Gamma}^{-1}(\tilde{q},\tilde{\omega}) }{\partial \tilde{\omega}} \Bigg|_{\tilde{\omega}= \tilde{\omega}_b} (\tilde{\omega} - \tilde{\omega}_b(\tilde{q},\tilde{\mu})) = F_{\tilde{\Gamma}}(\tilde{q},\tilde{\omega}_b) (\tilde{\omega} - \tilde{\omega}_b(\tilde{q},\tilde{\mu}))
\end{equation}
where we have defined the coefficient $F_{\tilde{\Gamma}}(\tilde{q},\tilde{\omega}_b) \in \mathbb{R}$, which is real to agree with $\text{Im}[\tilde{\Gamma}^{-1}(\tilde{q}, \tilde{\omega} + i \epsilon)] = 0$ when $\tilde{\omega}_b < \tilde{\omega}_{\text{th}}$, as noted above. Also, notice that the derivative $\partial_{\tilde{\mu}} F_{\tilde{\Gamma}}(\tilde{q},\tilde{\omega}_b)$ is real. With this approximation we can calculate the derivatives of $\tilde{\Gamma}^{-1}$
\begin{equation}
\frac{\partial \tilde{\Gamma}^{-1}}{\partial \tilde{\mu}} = \partial_{\tilde{\mu}} F_{\tilde{\Gamma}}(\tilde{q},\tilde{\omega}_b) (\tilde{\omega} - \tilde{\omega}_b(\tilde{q},\tilde{\mu})) - F_{\tilde{\Gamma}}(\tilde{q},\tilde{\omega}_b) \partial_{\tilde{\mu}} \tilde{\omega}_b(\tilde{q},\tilde{\mu})
\end{equation}
so that
\begin{equation}
\frac{\partial_{\tilde{\mu}} \tilde{\Gamma}^{-1}}{\tilde{\Gamma}^{-1}} = \frac{ \partial_{\tilde{\mu}} F_{\tilde{\Gamma}}(\tilde{q},\tilde{\omega}_b) (\tilde{\omega} - \tilde{\omega}_b(\tilde{q},\tilde{\mu})) - F_{\tilde{\Gamma}}(\tilde{q},\tilde{\omega}_b) \partial_{\tilde{\mu}} \tilde{\omega}_b(\tilde{q},\tilde{\mu}) }{F_{\tilde{\Gamma}}(\tilde{q},\tilde{\omega}_b) (\tilde{\omega} - \tilde{\omega}_b(\tilde{q},\tilde{\mu}))}
\end{equation}
When we calculate the imaginary part we obtain
\begin{equation}
- \text{Im} \Bigg[ \frac{\partial_{\tilde{\mu}} \tilde{\Gamma}^{-1}}{\tilde{\Gamma}^{-1}}   \Bigg] = - \text{Im} \Bigg[ \frac{ \partial_{\tilde{\mu}} F_{\tilde{\Gamma}}(\tilde{q},\tilde{\omega}_b) }{F_{\tilde{\Gamma}}(\tilde{q},\tilde{\omega}_b)} \Bigg] + \text{Im} \Bigg[ \frac{ \partial_{\tilde{\mu}} \tilde{\omega}_b(\tilde{q},\tilde{\mu}) }{\tilde{\omega} - \tilde{\omega}_b(q,\mu)} \Bigg].
\end{equation}
The first term is zero because it is a quotient of real quantities, while the last one gives the main contribution of the pole. Let us use the Sokhotski–Plemelj identity \cite{blanchard2015mathematical}
\begin{equation}
\frac{1}{\tilde{\omega} + i \epsilon - \tilde{\omega}_b(\tilde{q},\tilde{\mu})} = - i \pi \delta (\tilde{\omega} - \tilde{\omega}_b(\tilde{q},\tilde{\mu})) + \mathcal{P} \Bigg(\frac{1}{ \tilde{\omega} - \tilde{\omega}_b(\tilde{q},\tilde{\mu}) }\Bigg),
\end{equation}
such that the imaginary part becomes
\begin{equation}\label{eq_bound_freq_distribution}
- \text{Im} \Bigg[ \frac{\partial_{\tilde{\mu}} \tilde{\Gamma}^{-1}}{\tilde{\Gamma}^{-1}}   \Bigg] = - \text{Im} \Bigg[ i \pi \delta (\tilde{\omega} - \tilde{\omega}_b(\tilde{q},\tilde{\mu}))  \partial_{\tilde{\mu}} \tilde{\omega}_b(\tilde{q},\tilde{\mu})   \Bigg] = - \pi \delta (\tilde{\omega} - \tilde{\omega}_b(\tilde{q},\tilde{\mu})) \; \partial_{\tilde{\mu}} \tilde{\omega}_b(\tilde{q},\tilde{\mu})   .
\end{equation}
Here, we point out that the bound state frequency $\tilde{\omega}_b$ is real, so its derivative is also real, which allows us to obtain the last equality in the equation above. Given the complexity of the equations, it is convenient to calculate numerically the partial derivative $\partial_{\tilde{\mu}}\tilde{\omega}_b $. Hence, we have calculated the contribution of the pole associated to the bound state frequency $\tilde{\omega}_b < \tilde{\omega}_{\text{th}}$. However, we still need to calculate the complete contribution of the inverse vertex to the density, see equation \eqref{eq_Gaussian_fluct_inv_vert}. The approximation we will do is to extract the contribution from the pole at $\tilde{\omega}_b$ and add the rest of the integral. This is the main difficulty when using the integral over a continuous frequency $\tilde{\omega}$, the integrand acquires so many singularities that numerical convergence becomes difficult, specially close to the unitarity.\\

We have identified the contribution from the poles $\tilde{\omega}_b$ below the threshold frequency $ \tilde{\omega}_{\text{th}} $, which would not be captured by a numerical grid because they are sharp as a Dirac delta, see equation \eqref{eq_bound_freq_distribution}. For frequencies larger than the threshold, the inverse vertex can exhibit resonances that can be resolved with a fine numerical grid. Then, the contribution to the density correction due to Gaussian fluctuations can be split into bound state frequencies below the threshold frequency and the part that comes from the frequencies above $\tilde{\omega}_{\text{th}}$. We can divide the Gaussian correction to the density in the following way \cite{Shenoy_nsr}:
\begin{equation}\label{eq_Gaussian_fluct_numerical_prefinal}
\tilde{n}_{G} = - \frac{3}{2 } \int_{Q_b}  d\tilde{q} \; \tilde{q}^2 \,  n_{B}(\tilde{\omega}_{b}(\tilde{q},\tilde{\mu}) )  \; \partial_{\tilde{\mu}} \tilde{\omega}_b(\tilde{q},\tilde{\mu})       - \frac{3}{2 \pi } \int_{ 0 }^{\infty} d\tilde{q} \; \tilde{q}^2 \, \int_{ - \infty }^{\infty}  d \tilde{\omega} \; n_{B}(\tilde{\omega}) \; \text{Im} \Bigg[ \frac{\partial_{\tilde{\mu}} \tilde{\Gamma}^{-1}}{\tilde{\Gamma}^{-1}}   \Bigg]
\end{equation}
where $Q_{b}$ are the values of $\tilde{q}$ at which a bound state below threshold exist, see equation \eqref{eq_bound_freq_def}. The integral over frequency in the last term of equation \eqref{eq_Gaussian_fluct_numerical_prefinal} requires the evaluation of the inverse vertex $\tilde{\Gamma}^{-1}$ and its numerical derivative $\partial_{\tilde{\mu}}\tilde{\Gamma}^{-1}$, which we have discussed in equation \eqref{eq_inverse_vertex2}. Even if the integrand of the last term is different from zero in the interval $[\tilde{\omega}_{\text{th}}, \infty)$, we might find the particular case of frequency zero, where the Bose distribution has a singularity $n_{B}(0)$. To avoid it, we can use the property of the Bose distribution $n_{B}(-\tilde{\omega}) = - 1 - n_{B}(\tilde{\omega}) $ to write the integral in the interval $(0,\infty)$ and use a semi-open quadrature rule \cite{book_press2007numerical}. We obtain,
\begin{equation}\label{eq_Gaussian_fluct_numerical_final}
\tilde{n}_{G} = - \frac{3}{2 } \int_{Q_b}  d\tilde{q} \; \tilde{q}^2 \,  n_{B}(\tilde{\omega}_{b}(\tilde{q},\tilde{\mu}) )  \; \partial_{\tilde{\mu}} \tilde{\omega}_b(\tilde{q},\tilde{\mu})       - \frac{3}{2 \pi } \int_{ 0 }^{ \tilde{q}_{\text{max}} } d\tilde{q} \; \tilde{q}^2 \, \int_{ 0 }^{\tilde{\omega}_{\text{max}}}  d \tilde{\omega} \; \Big[ n_{B}(\tilde{\omega}) [ f(\tilde{\omega},\tilde{q}) - f(- \tilde{\omega},\tilde{q}) ] - f(-\tilde{\omega},\tilde{q}) \Big]
\end{equation}
where $ f(\tilde{\omega},\tilde{q}) = \text{Im}[ \partial_{\tilde{\mu}} \tilde{\Gamma}^{-1} / \tilde{\Gamma}^{-1}   ]$. The Gaussian correction becomes more important at unitarity and on the BEC side, where we have $\tilde{\beta}^{-1} \approx 0.25$ [see Figure \ref{fig_plot_Integral} a)]. The signficant values at $\tilde{q}$ occur when the kinetic energy associated to the center of mass is not suppressed by the thermal distribution $\tilde{q}^2/ 4 < \tilde{\beta}^{-1}$. Hence, we can choose $ \tilde{q}_{\text{max}} = 8 $ to integrate safely over the thermal energy. We can use a nonlinear Gauss–Legendre quadrature with points strictly inside the interval $[0,\tilde{q}_{\text{max}}]$ to avoid possible singularities at zero and capture the low energy terms. The frequency integral has a cutoff $\tilde{\omega}_{\text{max}}$ which should be larger than $\tilde{\beta} \approx 10$ and should also reach the branch point of the square root of the inverse vertex, to capture the contribution of the quotient $\text{Im}[\partial _{\tilde{\mu}} \tilde{\Gamma}^{-1} / \tilde{\Gamma}^{-1} ]$. Using the value  part should capture the $ \tilde{q}_{\text{max}} = 8 $ and an estimate of $\tilde{\mu} \approx - 10$ we can choose $\tilde{\omega}_{\text{max}} \approx 30$. The branch point $\tilde{\omega}_{\text{th}}$ is important because if we evaluate at that point we might get numerical error from the square root and from the integral of the inverse vertex, see equation \eqref{eq_inverse_vertex2}. Hence, the numerical grid should avoid this point, which can be done by integrating in subintervals $(0, \tilde{\omega}_{\text{th}}) \cup ( \tilde{\omega}_{\text{th}} , \tilde{\omega}_{\text{max}})$.\\

Notice that the evaluation of the Gaussian correction to the density $\tilde{n}_{G}$ requires the consideration of several cases, such as the calculation of bound-state poles, and the evaluation of the inverse vertex for frequencies above the threshold frequency $\tilde{\omega}_{\text{th}}$. Although the real-frequency formulation provides insight of the physical contribution of each element, it increases the number of computational operations. In the following, we will present the alternative approach for calculating $\tilde{n}_{G}$ using Matsubara frequency sums, which has less operations, but requires a theoretical analysis before the implementation.\\

\subsection{Gaussian correction with Matsubara frequency sums}

Let us return to the expression in terms of Matsubara frequency sums, given in equation \eqref{eq_Gaussian_Matsubara},
\begin{equation}\label{eq_Gaussian_Matsubara_scaled}
\tilde{n}_{G} = - \frac{3}{2 \tilde{\beta}} \int_{0}^{\infty} d \tilde{q} \tilde{q}^2 \sum_{n \in 2 \mathbb{Z}} \frac{\partial}{\partial \tilde{\mu}} \text{ln} [ \tilde{\Gamma}^{-1}(\tilde{q}, i \tilde{\omega}_n)]
\end{equation}
where we have scaled the frequency with the one of the Fermi energy $\tilde{\omega}_n = \omega_n / \omega_F$, with $\varepsilon_F = \hbar \omega_F$, and we are considering bosonic Matsubara frequencies. For rearranging terms in the Matsubara frequency sums, for a fixed $\tilde{q}$, we can name
\begin{equation}\label{eq_Dn_def}
D_{n} = \frac{\partial}{\partial \tilde{\mu}} \text{ln} [ \tilde{\Gamma}^{-1}(\tilde{q}, i \tilde{\omega}_n)].
\end{equation}
We need to be careful when evaluating the Matsubara frequency sums, as pointed in several references \cite{Salasnich_tutor_path_int,Randeria_quantum_fluct}. As we will show, to obtain results that have a correct physical meaning we need to write explicitly the convergence factor that arises from the time ordering in Matsubara frequency space $\text{exp}(i \tilde{\omega}_{\bar{n}}\delta)$, with $\delta \rightarrow 0^{+}$. We can separate the frequency $n=0$ and identify the high frequency behavior of $D_{\bar{n}} $, as shown in Appendix \ref{appendx_Matsubara_sum}. We can extract the asymptotic behavior and calculate its contribution, while leaving an absolute convergent sum where we can remove the regulator. After this rearrangement, shown in Appendix \ref{appendx_Matsubara_sum}, we find
\begin{equation}\label{eq_Matsubara_sums_paired}
\sum_{n \in 2 \mathbb{Z}} D_{n} = \text{Re}[ D_{0}] + \frac{\tilde{\beta}}{2} + \sum_{\bar{n} = 1,2,3,...} 2 \text{Re}[ D_{\bar{n}}],
\end{equation}
where the second term arises from the time ordering and the high frequency behavior of the inverse vertex. The square root of the inverse vertex determines this behavior, so it is identified as a vacuum contribution, see $\tilde{\Gamma}^{-1}_{\text{vac}}$ in equation \eqref{eq_vacuum_inv_vertex}. We introduced the index $\bar{n}$ which takes values over all positive integers such that the bosonic Matsubara frequency is $\omega_{\bar{n}} = 2 \pi \bar{n}/(\hbar \beta)$, with explicit enumeration. Numerically, we can only consider a sum up to a finite value $N$. However, we can see that for large values of $n$ the sumand is approximately,
\begin{equation}\label{eq_tail_approx}
2 \text{Re}[ D_{\bar{n}}] \approx d_1 \bar{n}^{-3/2} + d_2 \bar{n}^{-2} + d_3 \bar{n}^{-5/2},
\end{equation}
where $d_i$ are coefficients of the asymptotic behavior at high frequencies that depend on the same arguments as the inverse vertex. In Appendix \ref{appendx_Matsubara_sum} we argue how to obtain these coefficients by using a series expansion. Qualitatively, we can estimate the coefficients $d_i$ by considering the square root of the inverse vertex, given in equation \eqref{eq_inverse_vertex2}, which becomes the dominant term for large $\omega_{\bar{n}}$,
\begin{equation}\label{eq_Gamma_inv_Matsubara}
\begin{split}
\tilde{\Gamma}^{-1} (\tilde{q}, i \tilde{\omega}_n) &\approx \sqrt{\frac{\tilde{q}^2}{4} -\tilde{\mu} - \frac{i \tilde{\omega}_n}{2} } - \frac{1}{k_F a_s}  \approx \sqrt{\frac{\tilde{\omega}_n}{2}  } \sqrt{ x-i  } - \frac{1}{k_F a_s}\\
&= \sqrt{\frac{\tilde{\omega}_n}{2}  } e^{- i \pi / 4} \Bigg(1 +  \frac{i}{\tilde{\omega}_n} \Bigg(\frac{\tilde{q}^2}{4} - \tilde{\mu}\Bigg) + \frac{1}{2} \Bigg[\frac{1}{\tilde{\omega}_n} \Bigg(\frac{\tilde{q}^2}{4} - \tilde{\mu}\Bigg) \Bigg]^2 - \frac{i}{2} \Bigg[ \frac{1}{\tilde{\omega}_n} \Bigg(\frac{\tilde{q}^2}{4} - \tilde{\mu}\Bigg) \Bigg]^3 + ... \Bigg) - \frac{1}{k_F a_s}
\end{split}
\end{equation}
where we have used the expansion
\begin{equation}\label{eq_series_sqrtx-i}
\sqrt{x-i} = \sqrt{-i} \Bigg(1 + \frac{ix}{2} - \frac{(ix)^2}{8} + \frac{(ix)^3}{16} + ... \Bigg)
\end{equation}
with
\begin{equation}
x = \frac{2}{\tilde{\omega}_n} \Bigg(\frac{\tilde{q}^2}{4} - \tilde{\mu}\Bigg),
\end{equation}
The asymptotic behavior of the partial derivative $\partial_{\tilde{\mu}} \tilde{\Gamma}^{-1}$ can be obtained from the series expansion, given in equation \eqref{eq_Gamma_inv_Matsubara},
\begin{equation}
\frac{\partial}{\partial \tilde{\mu}} \tilde{\Gamma}^{-1} (\tilde{q}, i \tilde{\omega}_n) =  \sqrt{\frac{\tilde{\omega}_n}{2}  } e^{- i \pi / 4} \Bigg( -\frac{i}{\tilde{\omega}_n}  -  \frac{1}{\tilde{\omega}_n^2} \Bigg(\frac{\tilde{q}^2}{4} - \tilde{\mu}\Bigg) + \frac{3 i}{2 \tilde{\omega}_n ^3} \Bigg(\frac{\tilde{q}^2}{4} - \tilde{\mu}\Bigg)^2  + ... \Bigg).
\end{equation}
When we divide the asymptotic expressions, we can estimate that the main powers of $ \partial_{\tilde{\mu}} \tilde{\Gamma}^{-1} / \tilde{\Gamma}^{-1} $ are $\omega_n^{-1} , \; \omega_n^{-3/2} , \; \omega_n^{-2} , \; \omega_n^{-5/2}$. However, the real part of the coefficient of $ \omega_n^{-1} $ is zero so it does not contribute to the sum in equation \eqref{eq_Matsubara_sums_paired}.  This leads us to estimate that the terms in the sum can be approximated by equation \eqref{eq_tail_approx}. If we include the Matsubara frequency dependence of the integral in the inverse vertex, we would find the same main terms with different coefficients, see Appendix \ref{appendx_Matsubara_sum}.\\


To calculate the contribution from the tail of the Matsubara sums we can fit numerically the parameters $d_1, \; d_2, \; d_3$ of equation \eqref{eq_tail_approx} to the last values $2 \text{Re}[ D_{\bar{n}}]$ of the sum and identify a Hurwitz zeta function \cite{Nemes_zeta}
\begin{equation}
\zeta (s,N) = \sum_{n=0}^{\infty} \frac{1}{(n + N)^{s}}.
\end{equation}
For fitting a continuous model, we can use the normalized index $\bar{n}/N$, where $N$ is the highest term in the sum that we can consider numerically, and fit final $40 \%$ of the retained terms, corresponding to $\bar{n}/N \in [0.6,1]$,
\begin{equation}
2 \text{Re}[ D_{\bar{n}}] = \bar{d}_1 \Bigg( \frac{\bar{n}}{N} \Bigg)^{-3/2} + \bar{d}_2  \Bigg( \frac{\bar{n}}{N} \Bigg)^{-2} + \bar{d}_3  \Bigg( \frac{\bar{n}}{N} \Bigg)^{-5/2},
\end{equation}
where $\bar{d}_j = d_j N^{-p_j}$ for $j=1,2,3$ with $(p_1, p_2, p_3) = (3/2,2,5/2)$. In Appendix \ref{appendx_Matsubara_sum} we show an expression from where the $d_j$ can be calculated, in terms of the inverse vertex. However, notice that calculating the coefficients would require several evaluations of $\tilde{\Gamma}^{-1}$ and its derivatives, see equation \eqref{eq_series_dis_Matsubara} in Appendix \ref{appendx_Matsubara_sum}. Hence, the total Matsubara sum can be approximated by
\begin{equation}
\sum_{n \in 2 \mathbb{Z}} D_{n} \approx \text{Re}[ D_{0}] + \frac{\tilde{\beta}}{2} + \sum_{\bar{n} = 1}^{N} 2 \text{Re}[ D_{\bar{n}}] + \sum_{j=1}^{3} \bar{d}_j N^{p_j} \zeta (p_j, N+1),
\end{equation}
where $D_{\bar{n}}$ was defined in term of the inverse vertex in equation \eqref{eq_Dn_def} with $\tilde{\omega}_{\bar{n}} = 2 \pi \bar{n} / (\hbar \tilde{\beta})$. In this approximation we are neglecting higher order corrections, which is valid for large $N$. It is important to estimate the tails because otherwise we would need a significant amount of terms for obtaining accurate results. As a qualitative comparison, the Hurwitz zeta function has an approximate error $R_M$ with an algebraic decay that requires several terms for achieving numerical precision, as we discuss at the en of Appendix \ref{appendx_Matsubara_important_tails}. Also, in the same Appendix, we show the enormous difference obtained if we neglect the tails in the Matsubara frequency sum. For concreteness we will write the Gaussian correction to the density in equation \eqref{eq_Gaussian_Matsubara_scaled} with the approximations,
\begin{equation}\label{eq_ng_Matsubara_final}
\tilde{n}_{G} \approx - \frac{3}{2 \tilde{\beta}} \int_{0}^{\tilde{q}_{\text{max}}} d \tilde{q} \tilde{q}^2 \Bigg[  \text{Re}[ D_{0}] + \frac{\tilde{\beta}}{2} + \sum_{\bar{n} = 1}^{N} 2 \text{Re}[ D_{\bar{n}}] + \sum_{j=1}^{3} \bar{d}_j N^{p_j} \zeta (p_j, N+1)  \Bigg],
\end{equation}
where we introduced a cutoff $\tilde{q}_{\text{max}}$ that should be large enough. To find a suitable value, we can estimate that energy contributions higher than the thermal energy would be negligible. For performing the integral over q we can use the same quadrature as in the continuous integration previously discussed, see equation \eqref{eq_Gaussian_fluct_numerical_final}.\\

The advantage of using the Matsubara frequency sum is that we do not have to deal with singularities and bound-state poles in the vertex function. However, the convergence of the sum is slow and, in general, an estimation of the neglected tail is required to achieve numerical convergence.\\

\subsection{Self-consistent solution of gap and number equation}

After analyzing two different ways to calculate the density correction due to Gaussian fluctuations, and setting the requirements for evaluating the gap and number equations, we need to solve them self consistently. While many methods can be used, we can follow an iterative procedure for keeping the self-consistency at every iteration. Let us denote the gap and number equations by
\begin{equation}
F_{g}(1/(k_F a), \tilde{\mu}, \tilde{\beta}_c) =  \frac{1}{k_F a_s} + \frac{2}{\pi} \int_{0}^{\infty} d \kappa \; \kappa^2 \Bigg[ \frac{\text{tanh}( \tilde{\beta}_c \tilde{\xi}_{\kappa} / 2 )}{\tilde{\xi}_{\kappa}} - \frac{1}{\kappa^2} \Bigg],
\end{equation}
\begin{equation}
F_{n}(1/(k_F a), \tilde{\mu}, \tilde{\beta}_c) = - 1 + \frac{3}{2 } \int_{0}^{\infty} d \kappa \; \kappa^2  \Bigg[ 1 - \text{tanh}(\tilde{\beta}_c \tilde{\xi}_{\kappa}/2)  \Bigg] + \tilde{n}_{G},
\end{equation}
respectively. The problem reduces to finding the roots $ F_{g}(1/(k_F a_s), \tilde{\mu}, \tilde{\beta}_c) = F_{n}(1/(k_F a_s), \tilde{\mu}, \tilde{\beta}_c) = 0 $. A simple approach consists in parametrizing the chemical potential as a function of the critical temperature by satisfying the gap equations. This allows us to satisfy the Thouless criterion, that corresponds to satisfying the gap equation. Hence, we parametrize the chemical potential as a function of the critical temperature $\tilde{\mu}_{g} (\tilde{\beta}_c)$, by solving the gap equation,
\begin{equation}
F_{g}(1/(k_F a_s), \tilde{\mu}_g , \tilde{\beta}_c) = 0
\end{equation}
and then we use this chemical potential function for determining the critical temperature from the number equation,
\begin{equation}
F_{n}(1/(k_F a_s), \tilde{\mu}_{g} (\tilde{\beta}_c), \tilde{\beta}_c) = 0,
\end{equation}
where we want to emphasize that the equation above is a function of $\tilde{\beta}_c$. The function $\tilde{\mu}_g (\tilde{\beta}_c)$ guarantees that we will always satisfy the Thouless criterion.\\

A suitable method for finding the roots of this type of equations is the Van Wijngaarden-Dekker-Brent Method \cite{book_press2007numerical}, which has been widely implemented in numerical libraries. A Newton-Raphson method can be used for solving the gap equation, as well. However, the number equation might not have a smooth behavior due to the divergence of the inverse vertex (the Thouless criterion). Hence, a method that does not rely on the smoothness is required for the number equation.\\

\begin{figure}[!h]
\includegraphics[scale=0.35]{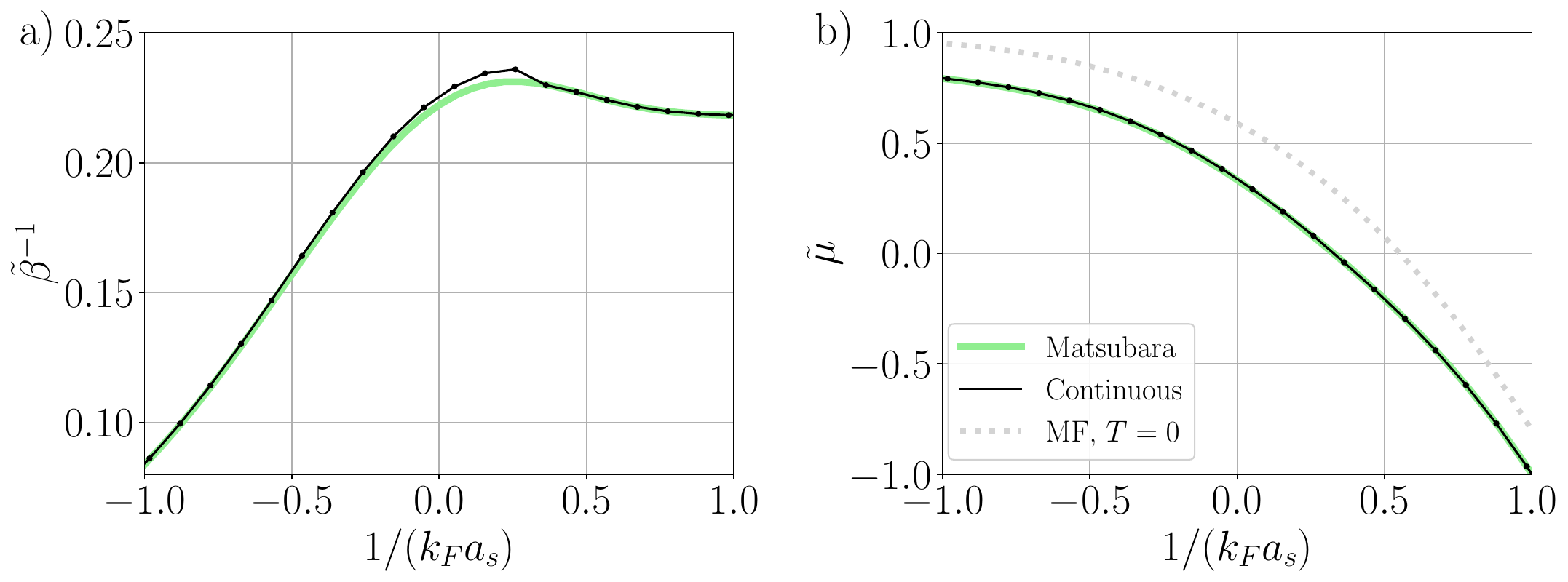}
\caption{a) Critical temperature $\tilde{\beta}^{-1} = T_c / T_F$, with $\varepsilon_F = k_B T_F$ and chemical potential $\tilde{\mu} = \mu / \varepsilon_F$ obtained using integration over continuous frequencies (black solid line with dots), using equation \eqref{eq_Gaussian_fluct_numerical_final}. For comparison we show the results obtained with the Matsubara frequency sums (light green line). For values $0 < 1/(k_F a_s) < 0.3$ the behavior of the critical temperature does not agree with the calculation obtained with Matsubara sums, see Figure \ref{fig_plot_Matsubara}. The small value of the chemical potential increases the contribution of singularities in $\kappa$ and $\tilde{\omega}$, see equation \eqref{eq_Gaussian_fluct_numerical_final}. The original calculation was reported in Ref. \cite{sa_de_melo-cross-glt}. For comparison we have included the mean-field (MF) chemical potential at zero temperature $T=0$ \cite{diat_Leggett,Ortiz}, shown with a light gray dotted line.}
\label{fig_plot_Integral}
\end{figure}


In Figure \ref{fig_plot_Integral} we show the behavior of the numerical results for different number of points used for integrating over the frequency and wave vectors. We can see that close to the unitarity the results have high fluctuations that are difficult to stabilize. In the extreme limits the behaviors are qualitatively correct with the ones reported in the literature \cite{sa_de_melo-cross-glt}. After the chemical potential becomes negative the integral over the frequency $\tilde{\omega}$ is mainly determined by the bound-state frequency poles that arise from the square root of inverse vertex. That is the reason of numerical stability on the BEC side.\\

\begin{figure}[!h]
\includegraphics[scale=0.35]{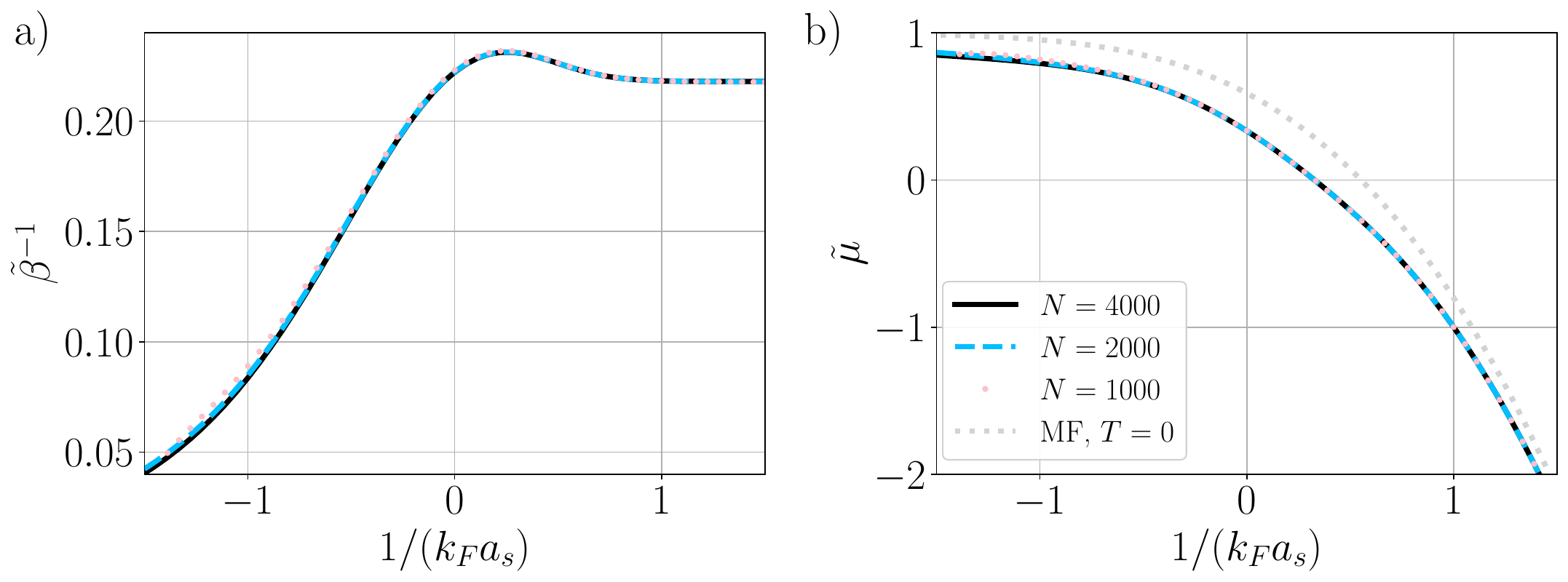}
\caption{Comparison of the numerical results obtained by changing the number of terms $N$ explicitly added in the Matsubara frequency sum, see equation \eqref{eq_ng_Matsubara_final}. a) Corresponds to the critical temperature scaled with the Fermi temperature $\tilde{\beta}^{-1} = T_c / T_F$, where $\varepsilon_F = k_B T_F$. b) Shows the chemical potential scaled with the Fermi energy $\tilde{\mu} = \mu / \varepsilon_F$. These results reproduce the original calculation of Ref. \cite{sa_de_melo-cross-glt}. For comparison we have included the mean-field chemical potential at zero temperature $T=0$ \cite{diat_Leggett,Ortiz}, shown with a light gray dotted line. We can see that Gaussian fluctuations decrease the chemical potential.}
\label{fig_plot_Matsubara}
\end{figure}

In Figure \ref{fig_plot_Matsubara} we show the results obtained using Matsubara frequency sums. We can see very robust results when we change the number of terms $N$ used for performing the sums. Differently from the approach that involves the integral, the numerical results are stable close to the unitarity, as shown in Figure \ref{fig_plot_Integral}. These results agree with those reported by S\'a de Melo, Randeria, and Engelbrecht \cite{sa_de_melo-cross-glt}.\\

\section{Concluding remarks}\label{sec_conclusion}

We have discussed the numerical stability of two approaches for calculating the thermodynamics of the BCS-BEC crossover at the critical temperature using Gaussian fluctuations. We have shown the numerical implementation of the well-known expression of the Gaussian correction to the density in terms of a continuous integral that comes from the analytic continuation of the inverse vertex to the complex plane. We also presented the calculation using discrete Matsubara frequency sums. We have also discussed the self-consistent solution of the gap and number equation preserving stationary condition of the action.\\

The well-known expression of the density correction due to Gaussian fluctuations is suitable for most theoretical studies \cite{sa_de_melo-cross-glt,DellAnna_critical_temp,book_Bruus}. It allows us to identify the main contributions and asymptotic behaviors, especially in the BEC limit. However, we have shown that using the integral over continuous frequencies introduces a significant amount of numerical operations. This is due to the non-analytic behavior of the inverse vertex and the displaced poles that arise from its analytic continuation to the complex plane. We discussed the calculation of the Cauchy principal value and the contribution of the bound-state frequencies.\\

To calculate numerically the density correction using Matsubara sums we found that a significant amount of terms is required. The key point is identify the asymptotic behavior using the correct convergence factor that comes from the time ordering in the partition function \cite{Salasnich_tutor_path_int}. Otherwise, we might obtain non-physical values, as exemplified in Appendix \ref{appendx_Matsubara_important_tails}. Differently from the calculation involving the integral, we do not need to deal with poles or non-analytic behaviors, which makes this method more stable for numerical implementation.\\

The methods detailed here can be applied to other variants of the BCS-BEC crossover, such as lower dimensions \cite{Kaschewski-corr-exp,Castin_fonctions,Gao_phase_1d,TT1,TT2} or confining potentials. It would be interesting to consider finite range interactions \cite{Caballero_contact,Obeso-univ_corr,Neri_pairing}, as well as other systems such as ultracold atoms in cavities \cite{JP1,JP2,JP3,Mivehvar02012021,Masalaeva_cavity,Natale_Synch_cav} and extend zero-temperature theories in that setting \cite{Zhang_gravimeter}. Perhaps, with the relevant extensions in out of equilibrium systems in effective stroboscopic states \cite{Brunelli_stroboscopic} with dynamical state\cite{Rajkov1}, finite temperature dynamical regimes \cite{Rajkov2,Rajkov3,Rajkov4,Kosior_nonequilibrium, Kormos_temp_dynamics} or Keldysh extensions \cite{kamenev2009keldysh,Taira}. Other venues of exploration might include systems in optical lattices\cite{Lewenstein} at finite temperature where additional complications emerge due to the change in dispersion, dimensionality, and correlated nature of the condensate and other emergent states (symmetry breaking), recent experiments are in the finite temperature regime \cite{doi:10.1126/science.ade4245,doi:10.1073/pnas.2600303123,B1}.

\section{Acknowledgments}
This work was partially supported by the grants
UNAM-DGAPA-PAPIIT: IG101826, UNAM-CIC: Apoyo a Laboratorios Nacionales 2025, and CONAHCYT/SECIHITI: LNC-2023-51.

\appendix

\section{The action in terms of free Green's functions}\label{appendx_action_greens}

In this section we show how to write the integrals of the action in terms of the free Green's function of a Schr\"odinger-type equation. Here, we will follow the convention of defining it as in equation \eqref{eq_free_green_func},
\begin{equation*}
G_{0}^{-1}(\vec{x}, \tau ; \vec{y}, t) = - \frac{1}{\hbar} \Bigg[ \hbar \frac{\partial }{\partial \tau} - \frac{\hbar^2}{2m} \nabla^{2}_{x} - \mu   \Bigg] \delta^{(3)} (\vec{x} - \vec{y}) \delta_{A}(t - \tau),
\end{equation*}
where the derivatives act on the Dirac deltas. For imposing the temporal antiperiodic boundary conditions we have introduced an antiperiodic Dirac delta with the property $\delta_{A}(t + \hbar \beta) = - \delta_{A}(t) $ \cite{Kalloniatis1994}. It is important to point out that different conventions for the Green's function exist in the literature, which might differ up to a sign or by the units.\\

Let us focus on the temporal terms of the action, given in equation \eqref{eq_free_action_balanced}. The temporal integral can be written as
\begin{equation}\label{eq_temp_term_derivative_S}
\int_{0}^{\hbar \beta}  d \tau \int d^{3}\vec{r} \phi_{\alpha}^{*}(\vec{r},\tau^{+}) \hbar \frac{\partial}{\partial \tau} \phi_{\alpha}(\vec{r},\tau) = \int_{0}^{\hbar \beta}  d \tau \int d^{3}\vec{r} \int_{0}^{\hbar \beta}  d t \int d^{3}\vec{x} \; \phi_{\alpha}^{*}(\vec{r},\tau^{+}) \hbar \delta_{A}(t - \tau) \delta (\vec{r} - \vec{x}) \frac{\partial}{\partial t} \phi_{\alpha}(\vec{x},t) ,
\end{equation}
where we have used the properties of the Dirac delta for introducing the integrals over $(\vec{x}, t)$. We can use integration by parts to obtain a derivative of the Dirac delta, which will later allow us to identify the expression of the free Green's function,
\begin{equation}
\int_{0}^{\hbar \beta}  d t \; \delta_{A}(t - \tau) \frac{\partial}{\partial t} \phi_{\alpha}(\vec{x},t) = \delta_{A}(t - \tau) \phi_{\alpha}(\vec{x},t) \bigg|_{t=0}^{t= \hbar \beta} - \int_{0}^{\hbar \beta}  d t \;  \frac{\partial}{\partial t}[\delta_{A}(t - \tau)] \phi_{\alpha}(\vec{x},t)
\end{equation}
We can use the antiperiodicity of both Dirac delta function and Grassmann field to show that the first term vanishes
\begin{equation}
\delta_{A}(\hbar \beta - \tau) \phi_{\alpha}(\vec{x},\hbar \beta) - \delta_{A}( - \tau) \phi_{\alpha}(\vec{x}, 0) = 0
\end{equation}
We can also change the derivative of the Dirac delta by noticing
\begin{equation}\label{eq_der_Dirac_delta_time}
\frac{\partial}{\partial t} [\delta_{A}(t- \tau)] = - \frac{\partial}{\partial \tau} [\delta_{A}(t- \tau)].
\end{equation}
Then, we obtain
\begin{equation}\label{eq_time-derivative_part}
\int_{0}^{\hbar \beta}  d t \; \delta_{A}(t - \tau) \frac{\partial}{\partial t} \phi_{\alpha}(\vec{x},t) = \int_{0}^{\hbar \beta}  d t \;  \frac{\partial}{\partial \tau}[\delta_{A}(t - \tau)] \phi_{\alpha}(\vec{x},t) .
\end{equation}
When we substitute equation \eqref{eq_time-derivative_part} in equation \eqref{eq_temp_term_derivative_S} we obtain the temporal derivative that corresponds to the free Green's function
\begin{equation}\label{eq_temp_part_greens}
\begin{split}
& \int_{0}^{\hbar \beta}  d \tau \int d^{3}\vec{r} \phi_{\alpha}^{*}(\vec{r},\tau^{+}) \hbar \frac{\partial}{\partial \tau} \phi_{\alpha}(\vec{r},\tau) \\
& = \int_{0}^{\hbar \beta}  d \tau \int d^{3}\vec{r} \int_{0}^{\hbar \beta}  d t \int d^{3}\vec{x} \; \phi_{\alpha}^{*}(\vec{r},\tau^{+}) \hbar \delta (\vec{r} - \vec{x}) \frac{\partial}{\partial \tau}[\delta_{A}(t - \tau)] \phi_{\alpha}(\vec{x},t).
\end{split}
\end{equation}

The other parts that belong to the grand-canonical functional $\Omega [\phi^{*}_{j}, \phi_{j-1}]$ can also be modified using integration by parts to introduce the corresponding term of the Green's function. Since constants and functions of position commute with the spatial Dirac delta and the Grassmann fields, we will focus on the Laplacian of the kinetic energy term,
\begin{equation}
\begin{split}
\int d^{3} \vec{x} \; \delta^{(3)}(\vec{r} - \vec{x}) \nabla^2_{x} \phi_{\alpha}(\vec{x}) &= \int d^{3} \vec{x} \, \nabla_{x} \cdot [ \delta^{(3)}(\vec{r} - \vec{x}) \nabla_{x} \phi_{\alpha}(\vec{x}) ] - \int d^{3} \vec{x} \, \nabla_{x} \delta^{(3)}(\vec{r} - \vec{x}) \cdot \nabla_{x} \phi_{\alpha}(\vec{x})  \\
& = \oint_{\partial V} d\vec{s}_{x} \cdot [ \delta^{(3)}(\vec{r} - \vec{x}) \nabla_{x} \phi_{\alpha}(\vec{x}) ] - \int d^{3} \vec{x} \, \nabla_{x} \delta^{(3)}(\vec{r} - \vec{x}) \cdot \nabla_{x} \phi_{\alpha}(\vec{x}) 
\end{split}
\end{equation}
where in the first equality we have used integration by parts and in the last one we used Gauss's theorem. Due to the boundary conditions, the Dirac delta and the Grassmann field have spatial periodicity. When we integrate over the surface of the box $\partial V$, we find that the outward normals of opposite points have opposite signs. Then the total surface integral becomes zero. We can integrate by parts again, and use a similar argument to obtain
\begin{equation}\label{eq_laplacian_part_greens}
\int d^{3} \vec{x} \; \delta^{(3)}(\vec{r} - \vec{x}) \nabla^2_{x} \phi_{\alpha}(\vec{x}) =  \int d^{3} \vec{x} \; [\nabla^2_{x} \delta^{(3)}(\vec{r} - \vec{x})]  \phi_{\alpha}(\vec{x}) =  \int d^{3} \vec{x} \; [\nabla^2_{r} \delta^{(3)}(\vec{r} - \vec{x})]  \phi_{\alpha}(\vec{x}) 
\end{equation}
where in the last equality we changed the derivative from $\vec{x}$ to $\vec{r}$ using the properties of the derivative of the Dirac delta, similar to equation \eqref{eq_der_Dirac_delta_time}.\\

Using equations \eqref{eq_temp_part_greens} and \eqref{eq_laplacian_part_greens} we can introduce the free Green's function into the action, 
\begin{equation}
\begin{split}
S_{\text{free}} [\phi^* , \phi] &= \sum_{\alpha = \uparrow, \downarrow} \int_{0}^{\hbar \beta}  d \tau  \int d^{3}\vec{r} \; \Bigg[  \phi_{\alpha}^{*}(\vec{r},\tau^{+}) \hbar \frac{\partial}{\partial \tau} \phi_{\alpha}(\vec{r},\tau)    \\
& \;\; +  \phi_{\alpha}^{*}(\vec{r}, \tau^{+})  \Bigg( - \frac{\hbar^2}{2m} \nabla^2 + V_{\text{ext}}(\vec{r}) + \varepsilon_{\alpha} - \mu  \Bigg) \phi_{\alpha}(\vec{r}, \tau) \Bigg]\\
&= \sum_{\alpha = \uparrow, \downarrow} \int_{0}^{\hbar \beta}  d \tau \int d^{3}\vec{r} \int_{0}^{\hbar \beta}  d t \int d^{3}\vec{x} \;  \phi_{\alpha}^{*}(\vec{r},\tau^{+}) [ - \hbar G_{0}^{-1} (\vec{r},\tau, \vec{x},t)  ] \phi_{\alpha}(\vec{x}, t).
\end{split}
\end{equation}
For identifying a Gaussian integral in terms of Nambu spinors, we can also make a change of variables to interchange $t$ for $\tau$ and $\vec{r}$ for $\vec{x}$. The Grassmann fields $\phi_{\alpha}(\vec{x},t)$ commute with the Green's function, but anticommute between them, so we would get a minus sign when we swap the conjugate field with the normal field,
\begin{equation}
\begin{split}
& \int_{0}^{\hbar \beta}  d \tau \int d^{3}\vec{r} \int_{0}^{\hbar \beta}  d t \int d^{3}\vec{x} \;  \phi_{\alpha}^{*}(\vec{r},\tau^{+}) [ - \hbar G_{0}^{-1} (\vec{r},\tau, \vec{x},t)  ] \phi_{\alpha}(\vec{x}, t) \\
& = -  \int_{0}^{\hbar \beta}  d \tau \int d^{3}\vec{r} \int_{0}^{\hbar \beta}  d t \int d^{3}\vec{x} \;  \phi_{\alpha}(\vec{r},\tau) [ - \hbar G_{0}^{-1} (\vec{x},t, \vec{r},\tau)  ] \phi_{\alpha}^{*}(\vec{x}, t^{+}) . 
\end{split}
\end{equation}
In particular, we use this equation for the $\downarrow$ component when writing the Green's function matrix in equation \eqref{eq_action_HS}. Differently, in the interaction terms with the auxiliary field we can easily introduce the spatial and temporal Dirac deltas. For example:
\begin{equation}
\int_{0}^{\hbar \beta} d \tau \int d^{3} \vec{r} \Delta^{*}(\vec{r}, \tau) \phi_{\downarrow} (\vec{r}, \tau) \phi_{\uparrow} (\vec{r}, \tau)  = \int_{0}^{\hbar \beta} d \tau \int d^{3} \vec{r} \int_{0}^{\hbar \beta}  d t \int d^{3}\vec{x} \Delta^{*}(\vec{r}, \tau) \phi_{\downarrow} (\vec{r}, \tau) \phi_{\uparrow} (\vec{r}, \tau)  \delta^{(3)} (\vec{r} - \vec{x}) \delta_{A} (t - \tau).
\end{equation}
These terms give the off-diagonal elements of the Green's function matrix in equation \eqref{eq_action_HS}.

\section{Integral with displaced poles of the inverse vertex}\label{appendx_Ig-plus}

Here we will derive the explicit form for evaluating the integral $I_{g}^{+}$ of the inverse vertex with displaced poles \eqref{eq_Ig_plus}. We will start from the integral
\begin{equation}
I_{g}^{+} = - \frac{1}{2} \int_{0}^{\infty} d \kappa \Bigg[ \frac{\kappa^2 F (\kappa, \tilde{q}, \tilde{\beta}, \tilde{\mu})}{\kappa^2 - \kappa_0^2 }  \Bigg].
\end{equation}
We can factorize the numerator using $\kappa_0^2 = r_0^2 + i \epsilon$, where $\epsilon$ is arbitrary small so we can always redefine it,
\begin{equation}
\frac{1}{\kappa^2 - \kappa_0^2} = \frac{1}{[\kappa + r_0 + i \epsilon] [\kappa - r_0 - i \epsilon]} = \frac{1}{\kappa + r_0} \Bigg[  i \pi \delta (\kappa - r_0) + \mathcal{P}\Bigg(\frac{1}{\kappa - r_0}\Bigg)  \Bigg]
\end{equation}
where we have used the Sokhotskii-Plemelj theorem, provided this term is inside an integral. Since the integral over $\kappa$ is for positive values we do not write the poles that are asymptotically close to the negative real axis. The Dirac delta can be easily integrated, but the principal value requires an explicit expression that can be implemented numerically. By means of L'Hôpital's rule we know how to calculate indeterminate expressions of the form $0/0$ when both numerator and denominator are smooth enough. We can introduce a zero to have a numerator that goes to zero and also obtain an integral whose principal value is known. The integral can be written in the following way \cite{Landau2018computational}:
\begin{equation}\label{eq_introduce_zero_principal}
- \frac{1}{2} \int_{0}^{\infty} d \kappa  \; \kappa^2 F (\kappa, \tilde{q}, \tilde{\beta}, \tilde{\mu}) \mathcal{P} \Bigg( \frac{1}{\kappa^2 - r_0^2 }  \Bigg) = - \frac{1}{2} \int_{0}^{\infty} d \kappa  \; [\kappa^2 F (\kappa, \tilde{q}, \tilde{\beta}, \tilde{\mu}) - \kappa_{0}^2 F (\kappa_0, \tilde{q}, \tilde{\beta}, \tilde{\mu}) + \kappa_0^2 F (\kappa_0, \tilde{q}, \tilde{\beta}, \tilde{\mu}) ] \mathcal{P} \Bigg( \frac{1}{\kappa^2 - r_0^2 }  \Bigg)
\end{equation}
The first two terms on the right hand side become indeterminate when $\kappa \rightarrow r_0$, while the last term is a principal value that does not depend on the function $F$ and we can calculate it explicitly using \cite{Marsden1999basic}
\begin{equation}
\int_{0}^{\infty} d \kappa \mathcal{P} \Bigg( \frac{1}{\kappa^2 - r_0^2 }  \Bigg) = \frac{1}{2 r_0} \text{ln} \Bigg|  \frac{\kappa - r_0}{\kappa + r_0}  \Bigg|_{\kappa = 0}^{\kappa = \Lambda} \rightarrow 0,
\end{equation}
where the cutoff $\Lambda \rightarrow \infty$, but we have explicitly written it because in practice we use a finite value. As mentioned, the rest of the integral in equation \eqref{eq_introduce_zero_principal} becomes indeterminate when $\kappa \rightarrow r_0$, but outside of a vicinity enclosing this point the integral is well behaved. Hence, we can split the integration interval $[0,\infty) = [0,r_0 - \epsilon] \cup [r_0 - \epsilon , r_0 + \epsilon] \cup [r_0 + \epsilon , \infty )$ and remove the principal value in the regions that do not contain $r_0$. We can use L'Hôpital's rule to approximate the integrand in the interval $[r_0 - \epsilon , r_0 + \epsilon]$:
\begin{equation}
\begin{split}
& - \frac{1}{2} \int_{r_0-\epsilon}^{r_0 + \epsilon} d \kappa  \; [\kappa^2 F (\kappa, \tilde{q}, \tilde{\beta}, \tilde{\mu}) - \kappa_{0}^2 F (\kappa_0, \tilde{q}, \tilde{\beta}, \tilde{\mu})  ] \mathcal{P} \Bigg( \frac{1}{\kappa^2 - r_0^2 }  \Bigg)\\
& =  - \frac{1}{2} \int_{r_0 - \epsilon}^{r_0 + \epsilon} d \kappa \frac{1}{2 r_0} [2 r_0 F (r_0, \tilde{q}, \tilde{\beta}, \tilde{\mu}) + r_{0}^2  \frac{dF}{d \kappa} (r_{0}, \tilde{q}, \tilde{\beta}, \tilde{\mu}) ].
\end{split}
\end{equation}

\section{Qualitative comparison of density corrections}\label{appendx_compare_bad_plots}

\begin{figure}[h!]
\includegraphics[scale=0.35]{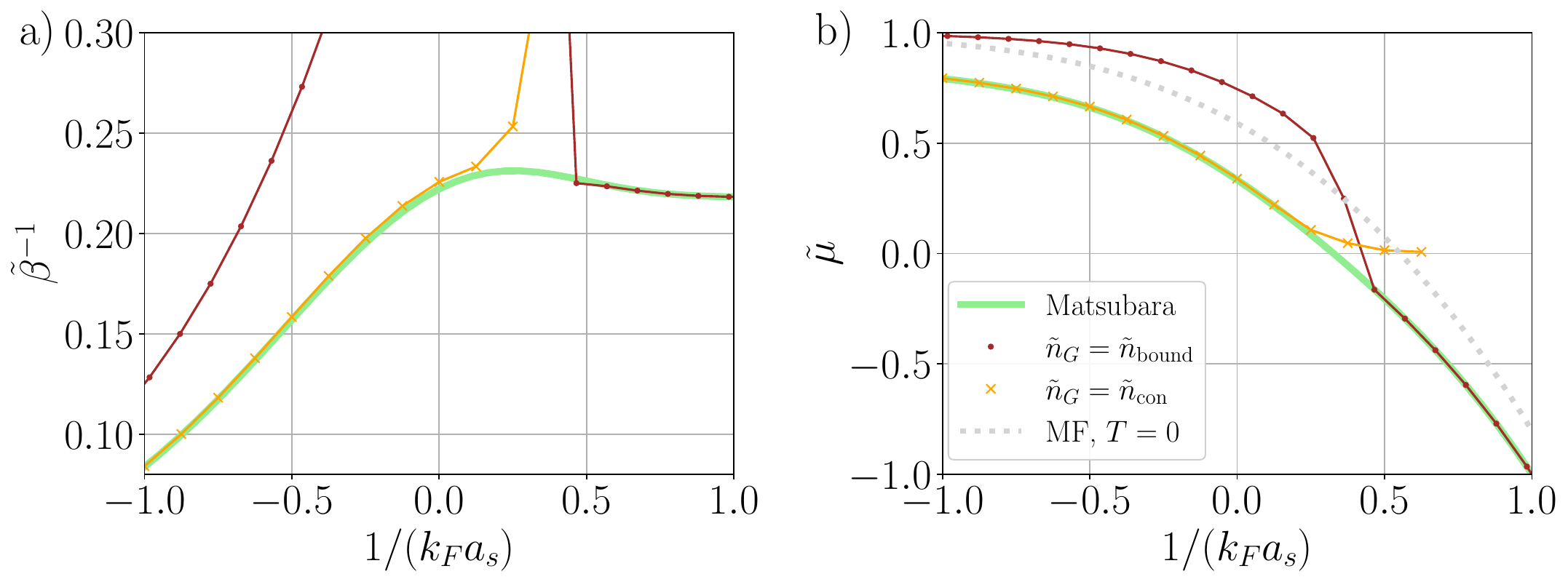}
\caption{a) Temperature $\tilde{\beta}^{-1}$ and chemical potential $\tilde{\mu}$ obtained by arbitrarily choosing the form of the Gaussian correction to the density. The brown dots show that on the deep BEC side the bound state frequency contribution is dominant. The yellow crosses show that the continuum frequency contribution is dominant in the approximately for $0 < 1/(k_F a_s) < 0.1$}
\label{fig_plot_bad_continuous}
\end{figure}

Here we qualitatively analyze the interplay between the two terms in the correction to the density due to Gaussian fluctuations, given in equation \eqref{eq_Gaussian_fluct_numerical_final}. Let us split the correction into two contributions:
\begin{equation}
\tilde{n}_{G} = \tilde{n}_{\text{bound}} + \tilde{n}_{\text{con}},
\end{equation}
where the first term corresponds to the bound state frequencies
\begin{equation}
\tilde{n}_{\text{bound}} = - \frac{3}{2 } \int_{Q_b}  d\tilde{q} \; \tilde{q}^2 \,  n_{B}(\tilde{\omega}_{b}(\tilde{q},\tilde{\mu}) )  \; \partial_{\tilde{\mu}} \tilde{\omega}_b(\tilde{q},\tilde{\mu})  .
\end{equation}
The other term is the integral over the continuum of frequencies
\begin{equation}
\tilde{n}_{\text{con}} =  - \frac{3}{2 \pi } \int_{ 0 }^{ \tilde{q}_{\text{max}} } d\tilde{q} \; \tilde{q}^2 \, \int_{ 0 }^{\tilde{\omega}_{\text{max}}}  d \tilde{\omega} \; \Big[ n_{B}(\tilde{\omega}) [ f(\tilde{\omega},\tilde{q}) - f(- \tilde{\omega},\tilde{q}) ] - f(-\tilde{\omega},\tilde{q}) \Big].
\end{equation}
In Figure \ref{fig_plot_bad_continuous} we show the result of arbitrarily setting $\tilde{n}_{G} = \tilde{n}_{\text{bound}}$, see brown dots. When the chemical potential becomes negative the contribution of the pole below the threshold $\tilde{\omega}_{th}$ becomes so important that it can determine the Gaussian correction without the contribution of the continuum of frequencies $\tilde{n}_{\text{con}}$. This is known as the bosonic approximation \cite{DellAnna_critical_temp}. On the other hand, if we arbitrarily set $\tilde{n}_{G} = \tilde{n}_{\text{bound}}$, see the yellow crosses in Figure \ref{fig_plot_bad_continuous}, we find that on the BCS side and close to the unitarity, for $1/(k_F a) <0.1$, the continuum contribution is dominant. On the BCS side  $1/(k_F a) <0$ we do not calculate any bound state frequencies. Hence, the solid brown curve agrees with the mean-field approach on the BCS side.\\

\section{Matsubara frequency sum of the Gaussian correction to the density}\label{appendx_Matsubara_sum}

Here we will show how to obtain equation \eqref{eq_Matsubara_sums_paired} from the main text. Let us start with equation \eqref{eq_Gaussian_Matsubara_scaled},
\begin{equation}
\tilde{n}_{G} = - \frac{3}{2 \tilde{\beta}} \int_{0}^{\infty} d \tilde{q} \tilde{q}^2 \sum_{n \in 2 \mathbb{Z}} \frac{\partial}{\partial \tilde{\mu}} \text{ln} [ \tilde{\Gamma}^{-1}(\tilde{q}, i \tilde{\omega}_n)]
\end{equation}
where we have scaled the frequency with the one of the Fermi energy $\tilde{\omega}_n = \omega_n / \omega_F$, with $\varepsilon_F = \hbar \omega_F$, and we are considering bosonic Matsubara frequencies. For rearranging terms in the Matsubara frequency sums, for a fixed $\tilde{q}$, we can name
\begin{equation}
D_{n} = \frac{\partial}{\partial \tilde{\mu}} \text{ln} [ \tilde{\Gamma}^{-1}(\tilde{q}, i \tilde{\omega}_n)].
\end{equation}
We will also introduce explicitly the regulator that should come from the time ordering, which will show the appearance of a term due to contributions from the vacuum, represented by the square root in equation \eqref{eq_inverse_vertex2}. The regularized sum is
\begin{equation}
S = \lim_{\delta \rightarrow 0^{+}} \sum_{n \in 2 \mathbb{Z}} D_{n} e^{i \tilde{\omega}_n \delta},
\end{equation}
It is well known that we cannot exchange the order of the limit and the sum
\begin{equation}
\lim_{\delta \rightarrow 0^{+}} \sum_{n \in 2 \mathbb{Z}} D_{n} e^{i \tilde{\omega}_n \delta} \neq  \sum_{n \in 2 \mathbb{Z}} \lim_{\delta \rightarrow 0^{+}} D_{n} e^{i \tilde{\omega}_n \delta}
\end{equation}
If the sum was up to a finite value $N$, we could easily exchange the order, but for the infinite sum we need to perform the sum and then take the limit. We can split a finite number of terms and group positive and negative Matsubara frequencies,
\begin{equation}
\lim_{\delta \rightarrow 0^{+}} \sum_{n \in 2 \mathbb{Z}} D_{n} e^{i \tilde{\omega}_n \delta} = \lim_{\delta \rightarrow 0^{+}} \Bigg[ D_0 + \sum_{\bar{n} \neq 0} D_{\bar{n}} e^{i \tilde{\omega}_{\bar{n}} \delta}   \Bigg] =  D_0 + \lim_{\delta \rightarrow 0^{+}} \Bigg[ \sum_{ \bar{n} \neq 0} D_{\bar{n}} e^{i \tilde{\omega}_{\bar{n}} \delta}   \Bigg].
\end{equation}
We can add and subtract the high frequency asymptotic behavior of each element of the sum, which for high frequencies is $1/(i \tilde{\omega}_{\bar{n}})$. We will analyze more carefully the high frequency behavior, but notice that it comes from the square root of the inverse vertex, shown in equation \eqref{eq_inverse_vertex2} by replacing $\tilde{\omega}+ i \epsilon \rightarrow i \tilde{\omega}_n$. The sum becomes
\begin{equation}
\lim_{\delta \rightarrow 0^{+}} \sum_{n \in 2 \mathbb{Z}} D_{n} e^{i \tilde{\omega}_n \delta} =  D_0 + \lim_{\delta \rightarrow 0^{+}} \Bigg[ \sum_{ \bar{n} \neq 0}  \frac{1}{i \tilde{\omega}_{\bar{n}} } e^{i \tilde{\omega}_{\bar{n}} \delta}  \Bigg]  + \lim_{\delta \rightarrow 0} \Bigg[ \sum_{ \bar{n} \neq 0} D_{\bar{n}} e^{i \tilde{\omega}_{\bar{n}} \delta} - \frac{1}{i \tilde{\omega}_{\bar{n}} } e^{i \tilde{\omega}_{\bar{n}} \delta}  \Bigg].
\end{equation}
In the equation above, we can show that the second term gives us $\tilde{\beta} / 2$, which we will show later. The last sum is absolutely convergent because at high frequencies the terms decay as $\bar{n}^{-3/2}$. Hence, in this last sum we can take the limit $\delta \rightarrow 0^{+}$ and then perform the sum,
\begin{equation}\label{eq_intermediate_beta_step}
\lim_{\delta \rightarrow 0^{+}} \sum_{n \in 2 \mathbb{Z}} D_{n} e^{i \tilde{\omega}_n \delta} =  D_0 + \frac{\tilde{\beta}}{2}  +   \sum_{ \bar{n} \neq 0} \Bigg[ D_{\bar{n}}  - \frac{1}{i \tilde{\omega}_{\bar{n}} }  \Bigg] .
\end{equation}
In the last sum, we can group the positive frequencies with their corresponding negative value by noticing $D_{-\bar{n}} = D_{\bar{n}}^{*}$, except for the zero, to write the sum as
\begin{equation}
\lim_{\delta \rightarrow 0^{+}} \sum_{n \in 2 \mathbb{Z}} D_{n} e^{i \tilde{\omega}_n \delta} =  D_0 + \frac{\tilde{\beta}}{2}  +   \sum_{ \bar{n} = 1}^{\infty} 2 \text{Re}[ D_{\bar{n}} ]  -   \sum_{ \bar{n} = 1}^{\infty} 2 \text{Re}\Bigg[  \frac{1}{i \tilde{\omega}_{\bar{n}} }  \Bigg] .
\end{equation}
The last sum is purely imaginary, so its real part is zero. Hence we have arrived to an expression that does not depend on the time ordering and can can be performed explicitly,
\begin{equation}
\lim_{\delta \rightarrow 0^{+}} \sum_{n \in 2 \mathbb{Z}} D_{n} e^{i \tilde{\omega}_n \delta} =  D_0 + \frac{\tilde{\beta}}{2}  +   \sum_{ \bar{n} = 1}^{\infty} 2 \text{Re}[ D_{\bar{n}} ].
\end{equation}

Let us calculate explicitly the sum
\begin{equation}
 \lim_{\delta \rightarrow 0^{+}} \Bigg[ \sum_{ \bar{n} \neq 0}  \frac{1}{i \tilde{\omega}_{\bar{n}} } e^{i \tilde{\omega}_{\bar{n}} \delta}  \Bigg] = \frac{\tilde{\beta}}{2 \pi i} \sum_{ \bar{n} \neq 0 } \frac{ \text{ exp} [i 2 \pi \bar{n} \delta / \tilde{\beta}] }{\bar{n}} = \frac{\tilde{\beta}}{ \pi } \sum_{ \bar{n} = 1 }^{\infty} \frac{ \text{ sin} [ 2 \pi \bar{n} \delta / \tilde{\beta}] }{\bar{n}},
\end{equation}
where we have substituted the expression of the bosonic Matsubara frequency $\tilde{\omega}_{\bar{n}} = 2 \pi \bar{n}/ \tilde{\beta}$ and we have also considered a small $\delta$. We can identify the Fourer series in the interval $[0,1)$ of the following  sawtooth-like function 
\begin{equation}
f(x) =  \pi (1/2 - x) = \sum_{m=1}^{\infty} \frac{1}{m} \text{sin}(2 \pi m x)
\end{equation}
Upon substitution, we find the result used in equation \eqref{eq_intermediate_beta_step},
\begin{equation}
 \lim_{\delta \rightarrow 0^{+}} \Bigg[ \sum_{ \bar{n} \neq 0}  \frac{1}{i \tilde{\omega}_{\bar{n}} } e^{i \tilde{\omega}_{\bar{n}} \delta}  \Bigg] =  \lim_{\delta \rightarrow 0^{+}} \tilde{\beta} \Bigg(\frac{1}{2} - \frac{\delta}{\tilde{\beta}} \Bigg) =  \frac{\tilde{\beta}}{2}.
\end{equation}

Let us analyze with more detail the high-frequency behavior of the inverse vertex, which is necessary for identifying the vacuum contribution and the behavior of the tails in the Matsubara sums. We will use equation \eqref{eq_inverse_vertex2} of the main text with $\tilde{\omega} + i \epsilon \rightarrow i \tilde{\omega}_n$. For the square root we can use the same asymptotic expansion shown in equation \eqref{eq_series_sqrtx-i}. If we keep the square root as the leading term we find
\begin{equation}
\tilde{\Gamma}^{-1} \approx \sqrt{ - i \frac{\tilde{\omega}_{\bar{n}}}{2}},
\end{equation}
and
\begin{equation}
\frac{\partial \tilde{\Gamma}^{-1}}{\partial \tilde{\mu} } \approx - \frac{1 }{ 2 \sqrt{ - i \frac{\tilde{\omega}_{\bar{n}}}{2}} } .
\end{equation}
With this, we can justify that the leading term of the asymptotic behavior is exactly $D_{\bar{n}} = 1 / (i \tilde{\omega}_{\bar{n}})$, as mentioned in equation \eqref{eq_intermediate_beta_step}. For obtaining a robust asymptotic behavior we need to include the last integral in equation \eqref{eq_inverse_vertex2}. We can notice that the integrand decays exponentially, as discussed after equation \eqref{eq_F_integrand}. Hence, we can write a series expansion for the integral,
\begin{equation}
 \frac{2}{\pi} \int_{0}^{\infty} d \kappa \Bigg[ \frac{\kappa^2 F (\kappa, \tilde{q}, \tilde{\beta}, \tilde{\mu})}{i \tilde{\omega}_{\bar{n}} - 2 (\kappa^2 + \tilde{q}^2 /4 - \tilde{\mu}) }  \Bigg]  \approx \frac{M_1}{\tilde{\omega}_{\bar{n}}  } + \frac{M_2}{  \tilde{\omega}_{\bar{n}}^2  }
\end{equation}
where we will not write explicitly the coefficients because we are only interested in finding the dependence on the index $\bar{n}$ for finding an asymptotic behavior. Including the expansion from the square root and the terms from the integral we have
\begin{equation}
\tilde{\Gamma}^{-1} \approx s_1 \sqrt{\tilde{\omega}_{\bar{n}}} + \frac{s_2}{ \sqrt{\tilde{\omega}_{\bar{n}}} } + \frac{s_3}{ (\tilde{\omega}_{\bar{n}})^{3/2} } + \frac{s_4}{ (\tilde{\omega}_{\bar{n}})^{5/2} } + l + \frac{M_1}{\tilde{\omega}_{\bar{n}}  } + \frac{M_2}{  \tilde{\omega}_{\bar{n}}^2  }
\end{equation}
Also, we have
\begin{equation}
\frac{ \partial \tilde{\Gamma}^{-1}}{ \partial \tilde{\mu}} \approx  \frac{z_2}{ \sqrt{\tilde{\omega}_{\bar{n}}} } + \frac{z_3}{ (\tilde{\omega}_{\bar{n}})^{3/2} } + \frac{N_1}{\tilde{\omega}_{\bar{n}}  } + \frac{N_2}{  \tilde{\omega}_{\bar{n}}^2  }
\end{equation}
Then, the series expansion of the quotient is
\begin{equation}\label{eq_series_dis_Matsubara}
\begin{split}
\frac{\partial_{\tilde{\mu} } \tilde{\Gamma}^{-1}}{\tilde{\Gamma}^{-1}} =& \frac{z_2}{s_1} \frac{1}{\tilde{\omega}_{\bar{n}}} + \Bigg[ \frac{N_1 s_1 - l z_2}{s_1^2}\Bigg] \frac{1}{\tilde{\omega}_{\bar{n}}^{3/2} } + \Bigg[ -\frac{l N_1}{s_1^2} + \frac{(l^2 - s_1 s_2)z_2}{s_1^3} + \frac{z_3}{s_1}  \Bigg] \frac{1}{\tilde{\omega}_{\bar{n}}^{2} } \\
& + \Bigg[ \frac{N_2}{s_1} + \frac{N_1(l^2 - s_1 s_2)}{s_1^3} + \frac{(-l^3 - M_1 s_1^2 +2 l s_1 s_2)z_2}{s_1^4} - \frac{l z_3}{s_1^2}  \Bigg] \frac{1}{\tilde{\omega}_{\bar{n}}^{5/2} }
\end{split}
\end{equation}
Previously, we explicitly calculated the factor $z_2 / s_1$ and noticed that it is purely imaginary. Hence, with this expansion we can estimate the main terms of the Matsubara frequency sums would be approximately given by \eqref{eq_tail_approx}. We could use the equation \eqref{eq_series_dis_Matsubara} for calculating the coefficients $d_i$, although their calculation would require evaluating the inverse vertex multiple times. Hence we do not consider their explicit expression. For example,
\begin{equation}
d_1 = 2 \text{Re} \Bigg[ \frac{N_1 s_1 - l z_2}{s_1^2}\Bigg] \frac{1}{( 2 \pi / \tilde{\beta} )^{3/2} }.
\end{equation}

\section{Importance of the tails in Matsubara frequency sums}\label{appendx_Matsubara_important_tails}

\begin{figure}[h!]
\includegraphics[scale=0.35]{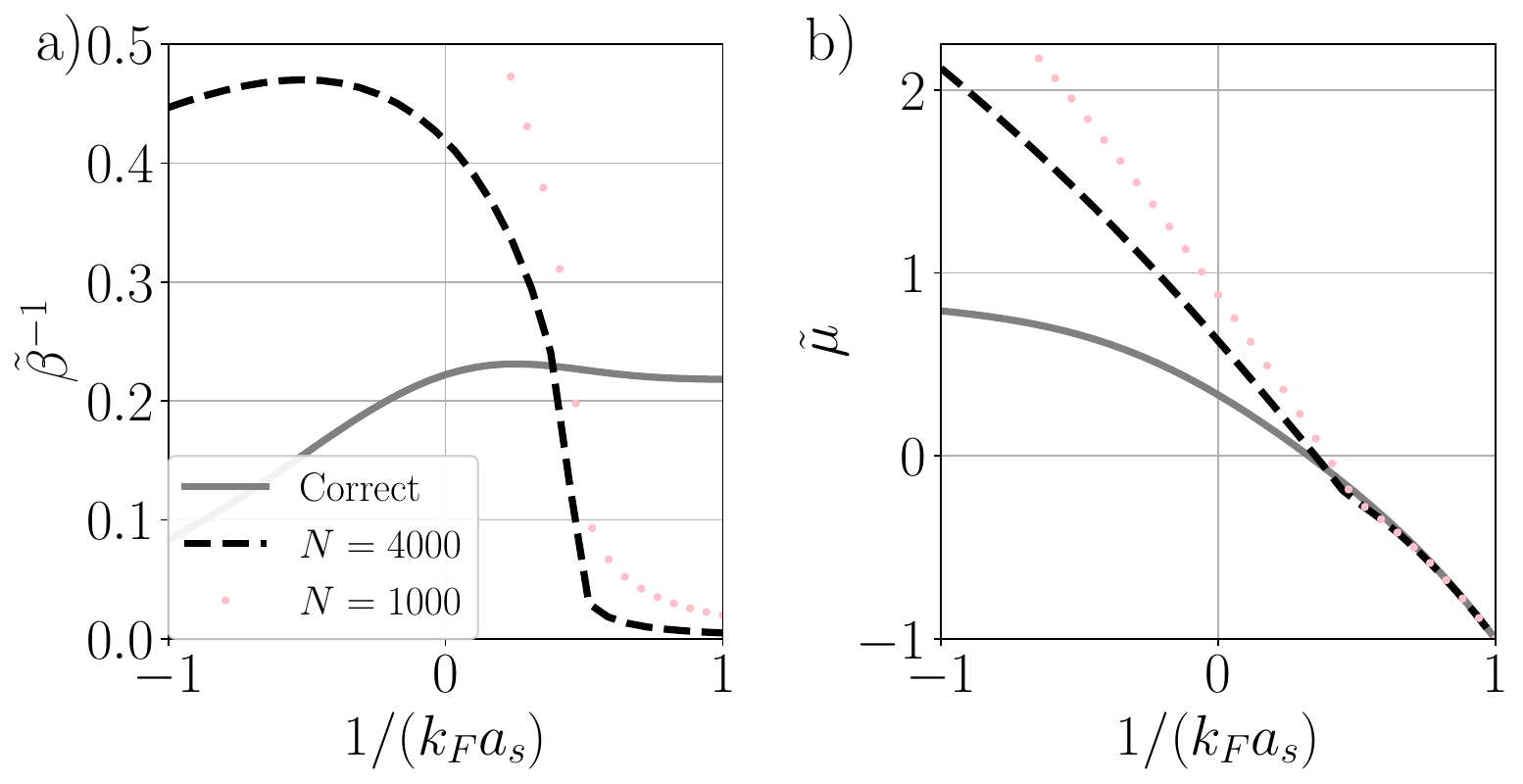}
\caption{Numerical results obtained without including the tails in the Matsubara frequency sum. a) Corresponds to the critical temperature scaled with the Fermi temperature $\tilde{\beta}^{-1} = T_c / T_F$, where $\varepsilon_F = k_B T_F$. b) Shows the chemical potential scaled with the Fermi energy $\tilde{\mu} = \mu / \varepsilon_F$. On the BCS side $1/(k_F a_s)< 0$ we can see an increased critical temperature and a chemical potential that is above the Fermi energy, revealing the noticeable error. On the BEC side $1/(k_F a_s) > 0$ the critical temperature drops, while the chemical potential agrees qualitatively, probably because the formation of molecules is a robust property contained in the gap equation.}
\label{fig_plot_bad_Matsubara}
\end{figure}

For discussing qualitatively the need of estimating the tail of the Matsubara sums we discuss a well know example of the Hurwitz zeta function $\zeta (s,N)$. We can find an upper bound for the tail by considering a continuous variable with an integral:
\begin{equation}
R_M = \sum_{n=M+1}^{\infty} (n + N)^{-s} \le \int_{M}^{\infty} (x + N)^{-s}\,dx = \frac{(M + N)^{- s+1}}{s - 1}
\end{equation}
If we consider $M+N = 8000$ we would get an error around 0.02, which has a very low precision. Increasing the number of points also increases the number of operations, which is not convenient. In Figure \ref{fig_plot_bad_Matsubara} we show a calculation without estimating the tail contribution.\\

\bibliography{main_backup.bbl}

\end{document}